\documentclass[11pt]{article}
\usepackage[T1]{fontenc}
\usepackage{stmaryrd}
\usepackage{amssymb}
\usepackage{fullpage}
\usepackage{mathrsfs}
\usepackage{mathtools} 
\usepackage[colorlinks=true,linkcolor=blue,citecolor=magenta,linktocpage=true]{hyperref}
\usepackage[numbers,sort,compress]{natbib}
\usepackage{tocloft}
\usepackage{titlesec}
\usepackage{amsmath}
\usepackage{tikz}
\usepackage{lmodern}
\usetikzlibrary{arrows.meta,backgrounds,calc,positioning,fit,shapes.multipart}

\definecolor{typeIIcol}{RGB}{200,220,245}
\definecolor{typeDcol}{RGB}{250,225,195}

\numberwithin{equation}{section}

\def\be#1\ee{\begin{align}#1\end{align}}
\def\bsub#1\esub{\begin{subequations}#1\end{subequations}}

\def\q{\qquad}
\def\f{\frac}

\def\de{\mathrm{d}}

\def\pe{\phantom{\ =}}

\begin{document}

\title{\Large{\textbf{\sffamily New class of type II solutions to general relativity\\ with non-aligned and non-null Maxwell field}}}
\author{\sffamily Marc Geiller$^1$, Hryhorii Ovcharenko$^2$, Antoine Vincenti$^1$}
\date{}
\date{\small{\textit{
$^1$ENS de Lyon, CNRS, LPENSL, UMR 5672, 69342 Lyon cedex 07, France\\
$^2$Charles University, Faculty of Mathematics and Physics,\\
Institute of Theoretical Physics, V Hole\v sovi\v ck\'ach 2, 18000 Prague 8, Czechia\\}}}

\maketitle
\thispagestyle{empty}

\begin{abstract}
We present a new class of type II algebraically special solutions to general relativity with a non-aligned and non-null electromagnetic field, and with vanishing cosmological constant. These solutions have a single repeated Debever--Penrose vector which is geodesic, shear-free, twist-free, and expanding. The existence of this class of solutions was previously suggested by Van den Bergh \cite{VandenBergh:2016ooq,VandenBergh:2018fuf}, but not explicitly constructed. We verify that our solutions correspond to an extension of the works by Griffiths \cite{Griffiths:1986vh} and Van den Bergh and Carminati \cite{VandenBergh:2020lvf}. This is done by performing our computations in a tetrad frame where the Faraday scalar $\Phi_1$ vanishes, and checking that the solutions have $\pi\neq0$ and $\text{Re}(\rho)\neq0$. The resolution technique leading to these solutions is inspired by the recent work of Ovcharenko and Podolsk\'y, who were able to extend the Pleba\'nski--Demia\'nski family to the case of non-aligned Maxwell fields by considering type D conformal-to-Carter spacetimes as their initial ansatz. Here we use a similar mechanism but start instead from type II conformal-to-Kundt spacetimes as the ansatz. The solutions are axisymmetric and have both a time-dependent and a static branch. The static branch can be integrated almost completely, resulting in a single non-linear ODE. In the generic case, we find its solution in the form of an infinite series. Particular cases in which the series truncates at a finite number of terms lead to three classes of solutions: i) type II generalizations of the Van den Bergh--Carminati solutions with flat topology, ii) type II solutions with two-dimensional sections corresponding to $\alpha$-Grushin spaces, iii) the type D solutions of Van den Bergh and Carminati. The time-dependent branch is not completely mapped, but we identify a type D subsector and exhibit several new type II solutions.
\end{abstract}

\newpage
\hfill
\tableofcontents
\thispagestyle{empty}
\newpage
\setcounter{page}{1}

\section{Introduction}

The search for exact solutions to general relativity is a quest as old as the field itself and still lasting to this day. In this endeavor, a particular role is played by algebraically special solutions. For such spacetimes, which have degenerate principal null directions, or so-called Debever--Penrose vectors, powerful classification methods and results can be obtained using the Newman--Penrose (NP hereafter) formalism and the notion of Petrov type. This has led for example to the celebrated results about the type D nature and properties of asymptotically-flat black hole solutions.

In the absence of matter sources, algebraically special vacuum solutions to general relativity have been studied extensively and are, in a certain sense, completely under control. Indeed, in this case almost all of the field equations can be integrated explicitly, the general form of the metric can be reconstructed, and one is left at the end of the day with a set of data subject to three real NP constraint\footnote{Here and in the rest of this work we use the terminology ``data'' and ``constraint'' in a loose sense, meaning simply that there are some functions required to satisfy some equations.} equations which are non-linear PDEs \cite{Stephani:2003tm} (see section 27). In this context, the problem of finding exact solutions reduces to that of finding data solving these residual equations. In the presence of a partially aligned and source-free Maxwell field, for which the Faraday and Weyl tensors share at least one principal null direction (PND), these results can be extended and one can also arrive at an explicit form of the metric with a set of data subject to constraint equations \cite{Stephani:2003tm} (see section 30). For type D spacetimes with a fully aligned Maxwell field, the most general solution was presented in \cite{Debever:1983pi,Debever:1984yxe}, and the corresponding expanding spacetimes form the Pleba\'{n}ski--Demia\'{n}ski family \cite{Plebanski:1976gy}. This contains for example the familiar Kerr--Newman black hole solution.

Algebraically special solutions with generic matter fields are far less studied and understood. In particular, this is the case in the presence of fully non-aligned Maxwell fields, for which none of the eigendirections of the Faraday tensor agree with any of the degenerate PNDs of the Weyl tensor. In this case, there is no known systematic resolution algorithm for the field equations, and only some particular families of solutions have been built on a case-by-case basis. For type D spacetimes with a non-aligned field, Van den Bergh and Carminati have presented a family of solutions with vanishing twist \cite{VandenBergh:2020lvf}. Recently, this result was extended by Ovcharenko and Podolsk\'{y} \cite{Ovcharenko:2025cpm} (see also \cite{Furugori:2026qbb}), who were able to find an 8-parameter family of type D solutions with non-aligned field, parametrized by a mass, a rotation, a NUT parameter, an acceleration, a magnitude for the electromagnetic field, a black hole charge, and two duality rotation angles. This can be understood as a twisting generalization of Van den Bergh--Carminati, or a non-aligned extension of Pleba\'{n}ski--Demia\'{n}ski.

The most general algebraically special case, which is that of type II solutions with a non-aligned field, has only received little attention. Van den Bergh has shown that when the PND is geodesic and shear-free the cosmological constant must necessarily vanish \cite{VandenBergh:2016ooq}. A notable work by Griffiths \cite{Griffiths:1986vh} has built non-twisting type II solutions which include as special cases a previous type II solution by Griffiths \cite{griffiths_1975_zjpfs-fep09}, the type III solution of Cahen and Spelkens \cite{cahen1967espaces}, the type N solution of Cahen and Leroy \cite{cahen1966exact}, and the type N solution of Szekeres~\cite{szekeres1966propagation}. This is summarized on figure 2 of \cite{VandenBergh:2016ooq}. Van den Bergh later found a class of twisting type III solutions \cite{VandenBergh:2018fuf} overlooked by Griffiths' construction~\cite{Griffiths:1986vh}.

Interestingly, the figures depicting the various known solutions in Van den Bergh's articles \cite{VandenBergh:2016ooq} and \cite{VandenBergh:2018fuf} identify several potential gaps in the literature, denoted with question marks in the diagrams. In particular, this points towards an analogue of Griffiths' construction where the NP spin coefficient condition $\pi=0$ is removed. In the present work we build precisely such solutions. The key technical step which enables the study of these non-aligned type II solutions with $\pi\neq0$ is borrowed and transposed from the Ovcharenko--Podolsk\'{y} (OP) construction \cite{Ovcharenko:2025cpm}. Indeed, instead of manipulating the numerous and intricate NP variables and equations in order to find conditions on the geometry, construct the tetrad and the metric, and solve the field equations, the OP analysis relies on a conformal transformation of the so-called type D Carter geometries. In essence, aside from the technicalities involved in actually solving the Einstein--Maxwell and Maxwell equations, their work relies on the idea of inducing and controlling the non-aligned field with a conformal transformation. Here we adapt the OP construction and perform a conformal transformation of a type II spacetime in order to obtain the ansatz with which we solve the field equations.

Let us now explain the details of our results and present at the same time the outline of the work. Naturally, we start in section \ref{sec:OP} by reviewing the OP construction. This illustrates the crucial role played by the conformal transformation parameter $\Omega$. Indeed, the starting type D geometry \eqref{OP ansatz} with $\Omega=1$ does not allow to describe non-aligned fields, but the conformally-related geometry obtained with $\Omega\neq1$ does. The OP resolution then proceeds with finding suitable assumptions which enable to solve the field equations to determine $\Omega$ and the other functions parametrizing the metric. Motivated by this observation about the OP construction, we consider in section \ref{sec:type II ansatz} a family of non-twisting type II geometries and their conformal relatives. When $\Omega=1$, the initial seed geometry corresponds in the vacuum case to the familiar Kundt and Robinson--Trautman (RT) solutions. After recalling some properties of these solutions, and in particular reviewing the resolution of the field equations, we study the conformal-to-Kundt and conformal-to-RT geometries. This enables to identify the first assumption required for our construction, namely the magnetic form \eqref{A_def} of the gauge field. Indeed, this assumption reduces the number of independent Maxwell field equations from four to one. We also introduce in section \ref{sec:type II ansatz} the Lorentz transformations required in order to reach the frame where the Faraday scalars are $\Phi_0=i\phi_0$ constant and $\Phi_1=0$.

Section \ref{sec:solving} contains the key results about the structure of the field equations and their resolution. We go through all of the field equations in a specific order, and explain at each step how to progress in the resolution. Some of the steps require new simplifying assumptions, and this is for example what selects the conformal-to-Kundt class within the initial family \eqref{type II seed}. In this process, we also clearly identify where the condition $\pi\neq0$ is encoded and where our construction differs from Griffiths'. At the end of the day, the resolution algorithm terminates with the two Einstein--Maxwell equations \eqref{final constraints} which must be solved by specifying the data \eqref{final free functions}. Part of this data originates from the metric ansatz itself, and the rest are integration functions appearing when solving various radial PDEs. This structure is similar to that obtained for aligned algebraically special solutions \cite{Stephani:2003tm} or for the vacuum Kundt and RT spacetimes (e.g. the famous RT equation), as reviewed in section \ref{sec:Kundt and RT}. In short, the resolution of the field equations does not lead to a unique solution, and cannot actually be completed generically. Instead, we are left with data satisfying constraints, and there are various ways of solving these constraints, leading to solutions with various algebraic types and properties. Luckily, it is easy to show that with the data \eqref{final free functions} we can always find non-trivial type II solutions to \eqref{final constraints}. Since generic solutions have a single Killing vector and are time-dependent, we separate the rest of the analysis between the static and the time-dependent case.

Section \ref{sec:static case} is devoted to the study of the static case, which can be solved almost completely. Out of the two remaining field equations \eqref{final constraints}, the first one can be solved exactly, and the second one takes the form \eqref{final Omega 0 EOM}, with solutions depending on the constant $K$. For generic values, the solutions can be found in terms of infinite series for which we find the recursion relation between the coefficients. These series truncate to a finite number of terms in two cases, which we refer to as $K<0$ and $K>0$. In order to interpret the resulting type II solutions in these branches, we study various limiting cases. This enables us to interpret our new static type II solutions as generalizations of the Van den Bergh--Carminati solutions with flat topology when $K<0$, and as type II solutions with angular sections given by the so-called $\alpha$-Grushin plane when $K>0$. When $K=0$, we show in section \ref{sec:static type D} that all the solutions are type D and can be mapped to the Van den Bergh--Carminati class. A summary of these results obtained in the static case can be found on the scheme \ref{main scheme} below, where we represent the new type II solutions and their relationship to various known limiting cases.

Finally, we study the time-dependent solutions in section \ref{sec:time-dep case}. After presenting the explicit form of the two remaining Einstein--Maxwell equations \eqref{final constraints}, which cannot be solved in full generality, we identify in section \ref{sec:time-dependent type D} a subset of solutions which are of type D. The question of whether their time-dependency is a coordinate artifact or not remains open in the general case. We then briefly present in section \ref{sec:time-dependent type II} a set of simplifying assumptions which lead to two alternative branches of time-dependent type II solutions, while leaving their physical interpretation open. We summarize our work and gather other open questions in the concluding section \ref{sec:conclusion}.

Throughout this work, we use the NP conventions and notations of the book \cite{Stephani:2003tm}, which are also the ones used by OP \cite{Ovcharenko:2025cpm}. Our choice of signature is mostly plus. We do not list explicitly all of the NP definitions and field equations, but simply recall the main ones which are directly relevant for the construction of our new solutions, namely the four Maxwell equations and the six sourced Einstein equations. These take the form
\bsub\label{full equations}
\be
(\text{M}_1)&\q\q D\Phi_1-\bar{\delta}\Phi_0=(\pi-2\alpha)\Phi_0+2\rho\Phi_1-\kappa\Phi_2,\\
(\text{M}_2)&\q\q D\Phi_2-\bar{\delta}\Phi_1=-\lambda\Phi_0+2\pi\Phi_1+(\rho-2\epsilon)\Phi_2,\\
(\text{M}_3)&\q\q\Delta\Phi_0-\delta\Phi_1=(2\gamma-\mu)\Phi_0-2\tau\Phi_1+\sigma\Phi_2,\\
(\text{M}_4)&\q\q\Delta\Phi_1-\delta\Phi_2=\nu\Phi_0-2\mu\Phi_1+(2\beta-\tau)\Phi_2,\\
(\text{E}_{ij})&\q\q\Phi_{ij}=2\Phi_i\bar{\Phi}_j,\q i,j\in\{0,1,2\},\label{EM equations}
\ee
\esub
to which we should add the vanishing\footnote{We will see that our non-aligned solutions must also have zero cosmological constant, in agreement with  \cite{VandenBergh:2016ooq}.} of the Ricci scalar $R=0$. We have indicated on the left the names by which these equations will be referred to. All of the detailed definitions can also be found directly in the ancillary Wolfram Mathematica file, whose structure is explained in appendix \ref{app:mathematica}. Throughout this work a dot $\cdot$ denotes $\partial_u$ and a prime $'$ denotes $\partial_x$.
~\\

\begin{figure}[!ht]
\centering
\begin{tikzpicture}[x=1.35cm, box/.style={draw, thick, fill=white, rounded corners=4pt, align=center, inner sep=5pt, minimum height=0.85cm}, arr/.style={-{Stealth[length=2.5mm]}, thick, rounded corners=6pt}]
\node[box, minimum width=3.4cm, minimum height=1.2cm, rectangle split, rectangle split parts=2, anchor=north] (GK) at (0,3.8) {Static case with generic $K$\nodepart{two}\footnotesize Section \ref{sec:static case}};
\node[box,anchor=north, text width=4.6cm, rectangle split, rectangle split parts=2, anchor=north] (Kp) at (-2.4,1.4)
{Special case with \\
$\displaystyle K=+\f{3}{2}c_0^2c_2^2d_1^3$
\nodepart{two}\footnotesize Section \ref{sec:special K positive}};
\node[box,anchor=north, text width=4.6cm, rectangle split, rectangle split parts=2, anchor=north] (Km) at (2.4,1.4)
{Special case with \\ $\displaystyle K=-\f{3}{2}c_0^2c_2^2d_1^3$
\nodepart{two}\footnotesize Section \ref{sec:special K negative}};
\begin{scope}[yshift=1cm]
\node[box, minimum width=3.2cm, rectangle split, rectangle split parts=2, anchor=north] (VdB) at (0,-3.5) {Special case with $K=0$\\Van den Bergh--Carminati \cite{VandenBergh:2020lvf} \nodepart{two}\footnotesize Section \ref{sec:static type D}};
\node[box, rectangle split, rectangle split parts=2, anchor=north] (hVdB) at (-3.4,-5.25) {Hyperbolic VdBC \nodepart{two}\footnotesize Appendix \ref{sec:hyperbolic VdBC}};
\node[box] (AII)  at (-3.4,-8.8) {Charged $AII$-metric};
\node[box, rectangle split, rectangle split parts=2, anchor=north] (fVdB) at (3.4,-5.25) {``Flat'' VdBC \nodepart{two}\footnotesize Section \ref{sec: flat VdB-C}};
\node[box] (AIII) at (3.4,-8.8) {Charged $AIII$-metric};
\node[box] (FT) at (0,-7.5) {Charged $C$-metric\\ in Bertotti--Robinson field \cite{Ovcharenko:2026byw,Furugori:2026qbb}};
\node[box, minimum width=3.4cm, minimum height=1.1cm, rectangle split, rectangle split parts=2, anchor=north] (CC)  at (-2.0,-9.8) {Charged $C$-metric \nodepart{two}\footnotesize Section \ref{sec: charged C metric}};
\node[box, minimum width=3.4cm, minimum height=1.1cm, rectangle split, rectangle split parts=2, anchor=north] (SBR) at (2.0,-9.8)  {Schwarzschild--Bertotti--Robinson \nodepart{two}\footnotesize Section \ref{sec: Schwarzschild BR}};
\end{scope}
\draw[arr] (GK.text split west) -| (Kp.north);
\draw[arr] (GK.text split east) -| (Km.north);
\draw[arr] (GK.south) -- (VdB.north);
\draw[arr] (VdB.text split west) -| node[font=\footnotesize, above, pos=0.3, align=center] {hyperbolic\\[-2pt] topology} (hVdB.north);
\draw[arr] (VdB.south) -- node[font=\footnotesize, right, align=left] {spherical\\[-2pt] topology} (FT.north);
\draw[arr] (VdB.text split east) -| node[font=\footnotesize, above, pos=0.3, align=center] {flat\\[-2pt] topology} (fVdB.north);
\draw[arr] (fVdB) -- node[font=\footnotesize, right, align=left] {aligned\\[-2pt] field} (AIII);
\draw[arr] (hVdB) -- node[font=\footnotesize, left, align=right] {aligned\\[-2pt] field} (AII);
\draw[arr] (FT.south) ++(-1.0,0) -- (CC.north);
\draw[arr] (FT.south) ++(1.0,0) -- (SBR.north);
\coordinate (rr) at ($(Km.text split east -| AIII.east)+(0.5,0)$);
\draw[arr] (Km.text split east) -- (rr) |- node[font=\footnotesize, left, pos=0.24, align=right] {aligned\\[-2pt] field} (AIII.east);
\begin{scope}[on background layer]
\coordinate (Dtop) at ($(VdB.north)+(0,0.75)$);
\node[fit=(VdB)(hVdB)(AII)(AIII)(CC)(SBR)(rr |- VdB)(Kp.west |- VdB)(Dtop), inner xsep=0.4cm, inner ysep=0.4cm, outer sep=0pt, fill=typeDcol, draw=typeDcol!60!black, thick, rounded corners=6pt] (RD) {};
\node[font=\bfseries,anchor=north west] at ($(RD.north west)+(0.15,-0.1)$) (TD) {Type D};
\node[text width=3.8cm, align=left, anchor=north west, inner sep=2pt] at ($(TD.south west)+(0,0)$) {\footnotesize\,Section \ref{sec:static type D}};
\node[fit=(GK)(Kp)(Km)(RD.west |- Km)(RD.east |- Km), inner xsep=0pt, inner ysep=0.2cm, fill=typeIIcol, draw=typeIIcol!60!black, thick, rounded corners=6pt] (RII) {};
\node[font=\bfseries,anchor=north west] at ($(RII.north west)+(0.15,-0.1)$) (TII) {Type II};
\node[text width=2.4cm, align=left, anchor=north west, inner sep=2pt] at ($(TII.south west)+(0,0)$) {\footnotesize\,Section \ref{sec:static type II}};
\end{scope}
\end{tikzpicture}
\caption{Description of all the static solutions investigated in this work. Each solution is characterized by the constant of integration $K$. A detailed explanation of how this constant appears is given in section \ref{sec:static type II}. For a generic value of the constant $K$, we find the most general static solution in the form of an infinite series, and this solution is of algebraic type II. Two special cases with $K=\pm\f{3}{2}c_0^2c_2^2d_1^3$ are also of type II and truncate to a finite number of terms. The special case with $K=0$ also truncates to a finite number of terms, and corresponds to the Van den Bergh--Carminati solution which is of algebraic type D. The rest of the elements of the scheme correspond to various topologies of the Van den Bergh--Carminati solution and their various subcases.}
\label{main scheme}
\end{figure}
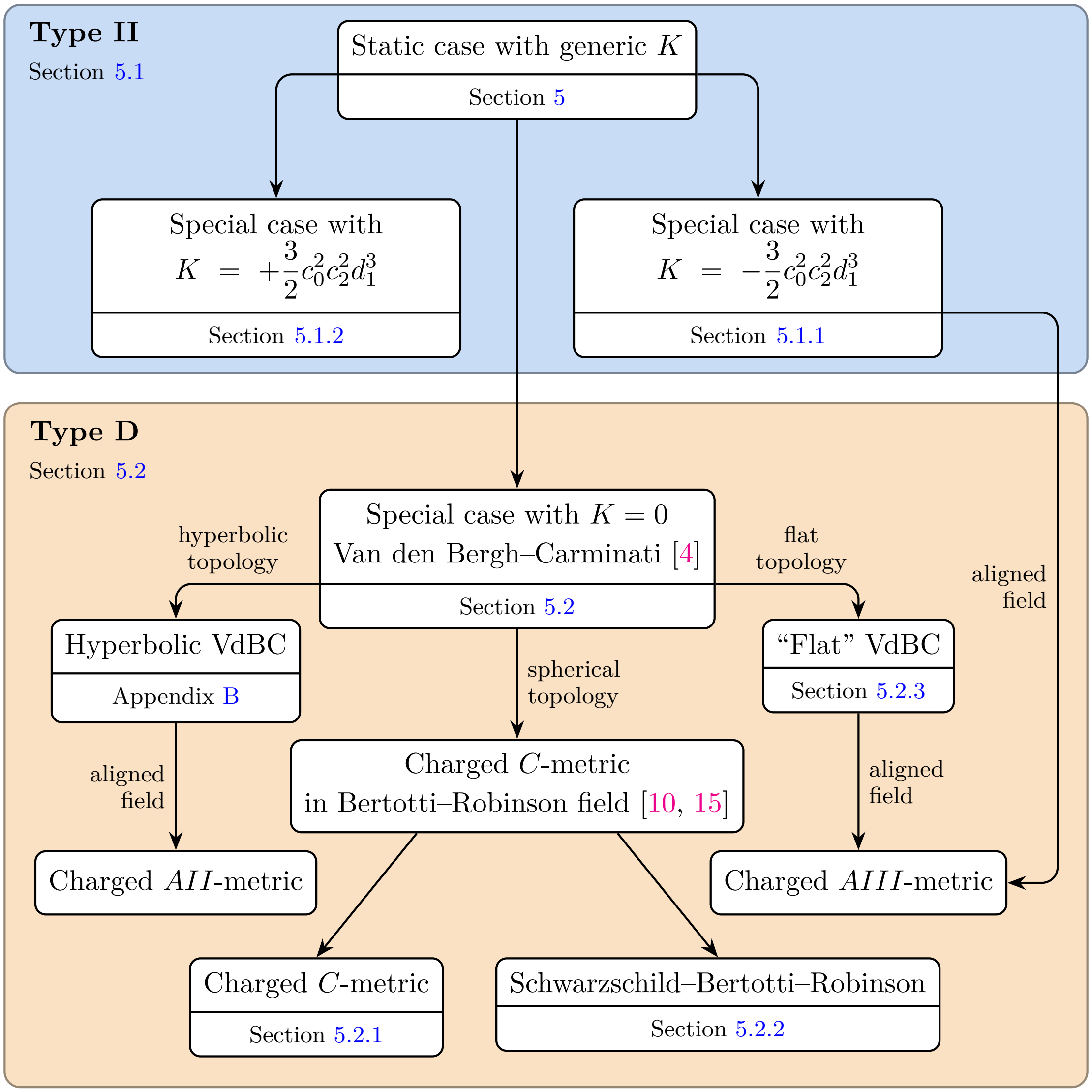

\newpage

\section{The Ovcharenko--Podolsk\'y solution}
\label{sec:OP}

We start by reviewing the construction of the OP family of solutions \cite{Ovcharenko:2025cpm}, with a particular emphasis on the role of the conformal factor as the key ingredient to provide an ansatz allowing the coupling to a non-aligned Maxwell field. In order to understand how this comes about, consider coordinates $x^\mu=(\eta,\sigma,p,q)$ and the null tetrad $e=(k,\ell,m,\bar{m})$ given by
\bsub\label{OP ansatz}
\be
k&=\f{\Omega}{\sqrt{2Q\rho^2}}\big(q^2\partial_\eta-\partial_\sigma+Q\partial_q\big),\\
\ell&=\f{\Omega}{\sqrt{2Q\rho^2}}\big(q^2\partial_\eta-\partial_\sigma-Q\partial_q\big),\\
m&=\f{\Omega}{\sqrt{2P\rho^2}}\big(p^2\partial_\eta+\partial_\sigma+iP\partial_p\big),\\
\bar{m}&=\f{\Omega}{\sqrt{2P\rho^2}}\big(p^2\partial_\eta+\partial_\sigma-iP\partial_p\big),
\ee
\esub
where $\rho^2=p^2+q^2$, and where $\Omega(p,q)$, $Q(q)$ and $P(p)$ are free functions. This tetrad is the starting point for the OP construction. Let us discuss its properties depending on the conformal factor $\Omega$.

\subsubsection*{$\boldsymbol{\Omega=1}$, Carter spacetimes}

When $\Omega=1$, the above tetrad describes the so-called off-shell Carter geometries \cite{Plebanski:1975xfb,Carter:1968ks,Gray:2025lwy}, which are of Petrov type D. Importantly, with this tetrad the only non-vanishing NP Ricci scalar is $\Phi_{11}$, along with the Ricci scalar $R$ itself. Because $\Phi_{00}=0=\Phi_{22}$, the sourced Einstein equations \eqref{EM equations} then imply in particular that the on-shell spacetimes can only support Maxwell fields with $\Phi_0=0=\Phi_2$, which must therefore necessarily be aligned.

\subsubsection*{$\boldsymbol{\Omega\neq1}$, conformal-to-Carter and OP spacetimes}

Since the Petrov type is a conformally-invariant notion, the geometries described by \eqref{OP ansatz} when $\Omega\neq1$ are also of type D. However, since the Ricci tensor is not conformally-invariant, introducing $\Omega\neq1$ can lead to new vacuum solutions which are different from the Carter ones with $\Omega=1$. This is for example the case of the vacuum Pleba\'nski–Demia\'nski solutions \cite{Plebanski:1976gy}, which can be written in conformal-to-Carter form \cite{Kubiznak:2007kh,Gray:2025lwy}.

In the presence of matter, the conformal transformation also has important consequences. Its effect in \eqref{OP ansatz} is to give non-vanishing expressions for all of the NP Ricci scalars $\Phi_{ij}$. For example we have $\Phi_{00}=Q\Omega\partial^2_q\Omega/(2\rho^2)=\Phi_{22}$. This therefore gives the possibility to construct, at least in principle, solutions of the sourced Einstein equations \eqref{EM equations} with a non-aligned Maxwell field. This is precisely what was achieved by OP in \cite{Ovcharenko:2025cpm}. Since $\Phi_{00}=\Phi_{22}$, the field equations \eqref{EM equations} imply that $\Phi_0$ and $\Phi_2$ (which are both functions of $q$ and $p$ only) must agree up to a phase, which OP assumes to be vanishing. The equality $\Phi_0=\Phi_2$ then leads to an important simplification of the Maxwell equations, of which only two end up being independent. Indeed, one can show that \eqref{OP ansatz} and $\Phi_0=\Phi_2$ implies the equalities $(\text{M}_1)=(\text{M}_4)$ and $(\text{M}_2)=(\text{M}_3)$. OP solves these two remaining Maxwell equations, and then proceeds with the resolution of the sourced Einstein equations. Using the same notations as in the paper, the upshot of their construction is a family of solutions with
\bsub
\be
\Omega^2&=c_{00}+c_{11}pq+c_{10}p+c_{01}q+c_{02}(q^2-p^2)+c_{12}pq^2+c_{21}p^2q+c_{22}q^2p^2,\\
P&=\hat{a}_0+\hat{a}_1p+\hat{a}_2p^2+\hat{a}_3p^3+\hat{a}_4p^4,\\
Q&=\hat{b}_0+\hat{b}_1q+\hat{b}_2q^2+\hat{b}_3q^3+\hat{b}_4q^4,
\ee
\esub
and with a complex gauge field
\be
\mathbf{A}=\f{1}{4\bar{c}'}\left[\f{\partial_q\Omega-i\partial_p\Omega}{q+ip}\de\eta+\left(\f{q^2\partial_q\Omega+ip^2\partial_p\Omega}{q+ip}-\Omega\right)\de\sigma\right].
\ee
In the gauge chosen in \cite{Ovcharenko:2025cpm} with $c_{00}=1$, $c_{11}=-2$, and $c_{20}=-c_{02}$, the coefficients for the quartics $P$ and $Q$ are given by
\bsub
\be
\hat{a}_0&=\f{c_{02}-c_{01}^2/4}{4c'\bar{c}'},&\hat{b}_0&=\f{c_{02}+c_{10}^2/4}{4c'\bar{c}'},\\
\hat{a}_1&=\f{c_{02}c_{10}+c_{01}+c_{12}}{4c'\bar{c}'},&\hat{b}_1&=\f{c_{02}c_{01}-c_{10}-c_{21}}{4c'\bar{c}'},\\
\hat{a}_2&=-\f{1+c_{02}^2-c_{10}c_{12}-c_{22}+c_{01}c_{21}/2}{4c'\bar{c}'},&\hat{b}_2&=\f{1+c_{02}^2-c_{01}c_{21}-c_{22}+c_{10}c_{12}/2}{4c'\bar{c}'},\\
\hat{a}_3&=-\f{c_{02}c_{12}-c_{22}c_{10}-c_{21}}{4c'\bar{c}'},&\hat{b}_3&=-\f{c_{02}c_{21}+c_{22}c_{01}+c_{12}}{4c'\bar{c}'},\\
\hat{a}_4&=-\f{c_{02}c_{22}+c_{21}^2/4}{4c'\bar{c}'},&\hat{b}_4&=-\f{c_{02}c_{22}-c_{12}^2/4}{4c'\bar{c}'},
\ee
\esub
where $c'$ is a complex parameter\footnote{This is the only place where the prime $'$ does \textit{not} denote an angular derivative. This is inherited from the notations of \cite{Ovcharenko:2025cpm}.}. This family of solutions is parametrized by 6 real parameters $(c_{10},c_{01},c_{02},c_{12},c_{21},c_{22})$ and by the complex parameter $c'$. After explaining how the resolution of the field equations \eqref{full equations} leads to this solution, \cite{Ovcharenko:2025cpm} presents in detail the passage to so-called Pleba\'nski--Demia\'nski-like and Griffiths--Podolsk\'y-like coordinates, in which the physical interpretation of the free parameters and the various limiting cases become more transparent.

This brief summary of the OP construction illustrates the idea that the conformal transformation of a seed tetrad can lead conformal-to-seed geometries which are interesting ans\"atze from which one can try to solve the field equations \eqref{full equations} for non-aligned fields. We now extend this idea beyond a type D seed tetrad.

\section{Type II tetrad ansatz}
\label{sec:type II ansatz}

To present the construction of the new solution, we first discuss the choice and the properties of the type II seed tetrad, which will cover in particular both the Kundt and Robinson--Trautman geometries. We then perform a conformal transformation of this seed tetrad and exhibit simplifying assumptions about the geometry and the gauge field leading to a manageable form of the field equations, which can then be solved in order to arrive at the solutions. One of these simplifying assumptions will in particular select the Kundt class as the actual seed. We perform this construction in the same tetrad gauge as Griffiths \cite{Griffiths:1986vh}, i.e. with $\Phi_0=i\phi_0$ constant (with $\phi_0$ real) and $\Phi_1=0$, so that the final check of the condition $\pi\neq0$ lands us on the rightmost question mark of figure 2 in \cite{VandenBergh:2016ooq} or figure 1 in \cite{VandenBergh:2018fuf}.

Let us consider Bondi-like coordinates $x^\mu=(u,r,x,y)$ with a priori non-spherical ``angles'', and the family of null tetrad vectors
\bsub\label{type II seed}
\be
k&=\Omega\partial_r,\\
\ell&=\Omega\big(\partial_u+U\partial_r\big),\label{type II seed ell}\\
m&=\Omega r^{-p}\big(X\partial_x+iY\partial_y\big),\\
\bar{m}&=\Omega r^{-p}\big(X\partial_x-iY\partial_y\big),
\ee
\esub
where the dependency of the various free functions on the coordinates is
\be
\Omega(u,r,x),
\q\q
U(u,r,x),
\q\q
X(u,x),
\q\q
Y(u,x).
\ee
Here $p$ is a real parameter which is unrelated to the coordinate used in the previous section. This tetrad describes axisymmetric spacetimes which are algebraically special\footnote{One can note in passing that if we had detuned the radial powers in the $(x,y)$ angular parts of $m$ and $\bar{m}$ the geometry would have failed to be algebraically special.} of Petrov type II and whose PND is $k$. The corresponding line element is\footnote{It could seem natural to redefine $X\to X/\sqrt{2}$ and $Y\to Y/\sqrt{2}$, but we choose not to do so in order to minimize the amount of numerical factors in some of the equations below.}
\be\label{metric}
\de s^2=\f{1}{\Omega^2}\left(2U\de u^2-2\de u\,\de r+\f{r^{2p}}{2}\left(\f{\de x^2}{X^2}+\f{\de y^2}{Y^2}\right)\right).
\ee
For $p=0$ this geometry describes conformal-to-Kundt spacetimes, and for $p=1$ it describes conformal-to-Robinson--Trautman spacetimes\footnote{In this work, following \cite{Podolsk2019}, by Robinson--Trautman we mean spacetimes admitting a geodesic, shear-free, and twist-free null vector. This is weaker than another definition frequently used in the literature, which in addition requires having an aligned Ricci tensor \cite{Stephani:2003tm}}. As in the case of the conformal-to-Carter tetrad \eqref{OP ansatz}, it is interesting to study the effect of $\Omega$.

\subsection[$\Omega=1$, Robinson--Trautman and Kundt spacetimes]{$\boldsymbol{\Omega=1}$, Robinson--Trautman and Kundt spacetimes}
\label{sec:Kundt and RT}

When $\Omega=1$, the type II seed tetrad \eqref{type II seed} leads to
\be\label{property type II seed Omega=1}
\Phi_{00}=\f{p(1-p)}{r^2},
\q
\Phi_{01}=0,
\q
\rho=-\f{p}{r},
\q
\kappa=\epsilon=\pi=\sigma=\tau=0,
\q
\Psi_0=\Psi_1=0,
\ee
with all the other $\Phi_{ij}$, spin coefficients, and Weyl scalars non-vanishing. As expected, the PND $k$ is twist-free, shear-free and geodesic.

One major difference with the Carter geometry obtained when $\Omega=1$ in \eqref{OP ansatz} is that here the $\Phi_{ij}$'s do \textit{not} force the Maxwell field to be aligned. This means that the seed tetrad \eqref{type II seed} with $\Omega=1$ could in principle already be used to search for solutions of the sourced Einstein equations with a non-aligned field. However, searching for non-aligned solutions in this way is rather involved (for $p=1$, this would take us towards the construction of Griffiths \cite{Griffiths:1986vh}, which does not cover the case $\pi\neq0$). Instead, in the spirit of the OP construction presented above, we want the non-aligned Maxwell field to result from the conformal transformation of the seed tetrad. This gives much more control over the field equations and enables to find simplifying assumptions which facilitate their resolution. This motivates the use of a seed tetrad with $\Phi_{00}=0$, from which one can then generate a non-vanishing $\Phi_0\neq0$ by solving the sourced equation $(\text{E}_{00})$ in the conformal-to-seed geometry.

Two particular cases singled out by the requirement that $\Phi_{00}=0$ correspond to $p=1$ and $p=0$. This describes respectively Robinson--Trautman and Kundt geometries. Note however that \eqref{type II seed} with $\Omega=1$ does not give their most general form, which can be found instead in chapters 28 and 31 of \cite{Stephani:2003tm}, or chapters 18 and 19 of \cite{Griffiths:2009dfa}. For $p=0$ we recover indeed from $\rho=0$ the non-expanding property of Kundt geometries.

In order to become familiar with the structure of the field equations which are solved below in section \ref{sec:solving}, it is instructive to actually first solve the vacuum field equations for \eqref{type II seed} with $\Omega=1$. In vacuum, the field equation $\Phi_{00}=0$ implies that $p=1$ or $p=0$, so that the RT and Kundt geometries are the only two possibilities. Let us explain how the field equations are solved in each case.

\subsubsection*{Vacuum Robinson--Trautman}

From \eqref{property type II seed Omega=1} we already get that $\Phi_{01}=0$. For $p=1$ we then have $\Phi_{00}=0$. The vacuum field equation $\Phi_{02}=0$ is then solved by setting $X(u,x)=Y(u,x)X_0(x)$ where $X_0(x)$ is a new arbitrary function. This is the statement that, in RT spacetimes, the time dependency of the two-dimensional angular metric can only be in its conformal factor. For simplicity, let us now set $X_0(x)=1$. Next, the equation $R=0$ can be solved for $U$ to find
\be
U(u,r,x)=r\partial_u\ln Y+(Y')^2-YY''+\f{U_1(u,x)}{r}+\f{U_2(u,x)}{r^2},
\ee
where $U_1$ and $U_2$ are two radial integration constants. Equation $\Phi_{11}=0$ then requires that $U_2=0$, and $\Phi_{12}=0$ that $U_1(u,x)=M(u)$ be angle-independent. Finally, the last equation $\Phi_{22}=0$ is equivalent to the so-called RT equation
\be
\dot{M}-3M\partial_u\ln Y+Y^2(Y'')^2-Y^3Y''''=0.
\ee
We are therefore left with a single equation to solve, which relates the time-dependent mass profile $M(u)$ to the angular profile $Y(u,x)$. Solutions can be of any Petrov type \cite{Stephani:2003tm,Griffiths:2009dfa}, and for example we have
\bsub
\be
&Y=x^{3/2}&& M=m&&\text{type II},\\
&Y=x^{3/2}&& M=0&&\text{type III},\\
&Y=1&& M=m&&\text{type D},\\
&Y=1&& M=0&&\text{type O},\\
&Y=e^{ux}&& M=0&&\text{type N}.
\ee
\esub
This simple construction illustrates a key feature which will also appear in section \ref{sec:solving} below, namely the fact that after the resolution of some of the field equations we are left with data (here given by $M$ and $Y$) satisfying constraint equations relating temporal and angular derivatives. Let us also illustrate this point with the Kundt spacetimes.

\subsubsection*{Vacuum Kundt}

From \eqref{property type II seed Omega=1} we already get that $\Phi_{01}=0$. For $p=0$ we then have $\Phi_{00}=0$. At the difference with the RT case discussed above, $\Phi_{02}=0$ is then automatically solved for Kundt, and does not imply any new conditions. Next, the equation $R=0$ can be solved for $U$ to find
\be
U(u,r,x)=rU_1(u,x)+U_0(u,x)-r^2\f{X}{Y^2}\Big(Y(XY')'-2X(Y')^2\Big),
\ee
where $U_0$ and $U_1$ are two radial integration constants. For the Kundt geometries which we are considering here we actually have that $R=-12\Psi_2$, so the solutions satisfy\footnote{To lift this restriction while staying in the Kundt class we have to add e.g. $W_x(u,r,x)\partial_x$ to $\ell$ in \eqref{type II seed}. Algebraic speciality then requires that $\partial_r^2W_x=0$, and we can then reach vacuum solutions with $\Psi_2\neq0$ when $\partial_rW_x\neq0$ \cite{Stephani:2003tm,Griffiths:2009dfa}. The same construction holds beyond axisymmetry.} $\Psi_2=0$ and therefore cannot be of type II or D. Equation $\Phi_{11}=0$ is then solved by setting $X(u,x)=X_0(u)Y^2/Y'$. At the difference with the RT case where the temporal relationship between $X$ and $Y$ is constrained, here for Kundt it is the angular relationship which is constrained, and $X_0(u)$ remains as a free function. Equation $\Phi_{12}=0$ then requires that $U_1(u,x)=M(u)+(\ln Y)(\partial_u\ln X_0)$ with a new angle-independent function $M$. Finally, the last equation $\Phi_{22}=0$ reduces to a lengthy constraint equation relating temporal and angular derivatives of $M(u)$, $X_0(u)$, $U_0(u,x)$, and $Y(u,x)$. There are many ways to solve this constraint equation, but for example one can first impose the equality $X=Y$, so that the two-dimensional angular metric is conformally-flat. This is done by setting $Y=Y_0(u)e^{xX_0}$ where $Y_0$ is now a free function. After this step, we can solve $\Phi_{22}=0$ for $U_0$ to find
\be
U_0(u,x)=U_{0,0}(u)+xU_{0,1}(u)+(\text{terms in $x$, $M$, $X_0$, $Y_0$}),
\ee
where $U_{0,0}$ and $U_{0,1}$ are free time-dependent angular integration constants. The resulting exact solution parametrized by the arbitrary time-dependent functions $(M,X_0,Y_0,U_{0,0},U_{0,1})$ is then of type III. In particular, one finds $\Psi_3=-Y\dot{X}_0$, so that setting $X_0(u)=x_0$ constant leads to type N. We then find $\Psi_4=-2x_0Y^2U_{0,1}$, meaning that setting $U_{0,1}=0$ leads to type O. We refer the reader to \cite{Stephani:2003tm,Griffiths:2009dfa} for Kundt solutions of other Petrov types.

The key point illustrated by these two examples in the vacuum case is that the initial ansatz and the integration of differential equations lead to free functions of the temporal and/or angular coordinates (here $u$ and $x$). These functions have to satisfy some constraint equations (which are just the remaining Einstein equations), and there is enough freedom in the parametrization to enable to always find solutions and to reach various algebraic types. For Kundt and RT, the resolution algorithm ends by solving first $\Phi_{12}=0$ and then $\Phi_{22}=0$. Similarly, we will see in section \ref{sec:solving} that for the new type II non-aligned solutions the remaining constraint equations are $(\text{E}_{12})$ and $(\text{E}_{22})$, and that they can always be solved although we don't have complete control over the generic resolution and the various branches of solutions in the time-dependent case.

\subsection[$\Omega\neq1$, the new class]{$\boldsymbol{\Omega\neq1}$, the new class}\label{sec:new ansatz}

Let us now study the properties of the new ansatz. When turning on the conformal transformation we obtain
\be
\Phi_{00}=\f{p(1-p)}{r^2}\Omega^2+\Omega\partial^2_r\Omega,
\q\quad
\rho=-\f{p}{r}\Omega+\partial_r\Omega,
\q\quad
\kappa=\sigma=0,
\q\quad
\Psi_0=\Psi_1=0,
\ee
with all the other NP data non-vanishing and $\Phi_{22}\neq\Phi_{00}$. Since $\kappa=0$ the vector $k$ is still geodesic, but the conformal transformation removes its affine character since now we have $k^\alpha\nabla_\alpha k_\mu=-\partial_r\Omega k_\mu$. The spin coefficients all turn out to be real, which is of course already the case when $\Omega=1$. The conformal-to-Kundt and conformal-to-RT geometries can be used to solve the vacuum field equations and obtain interesting solutions \cite{Podolsky:2019gro,Pravda:2016fue}. For example, Schwarzschild can be written in conformal-to-Kundt form, and we will recover this solution in section \ref{sec:static case} from the vacuum limit of the aligned case. Let us now move to the non-aligned case.

As we have explained above, in the OP construction the natural assumption that $\Phi_0=\Phi_2$ leads to a reduction from four to only two independent Maxwell equations. Here however, there is no significant simplification of the Maxwell equations even after assuming that $\Phi_1=0$ (which can always be achieved by a class I transformation) and/or either $\Phi_0=\Phi_2$ or $\Phi_0=i\phi_0$ constant (which can always be achieved by a class III transformation). Moreover, even in the a priori simplest case where $p=0$ and $\Phi_0=i\phi_0$ constant, the sourced Einstein equation $(\text{E}_{00})$ becomes $\Omega\partial^2_r\Omega=2|\phi_0|^2$, which does not admit an explicit solution.

These difficulties can actually be bypassed if we go back to the gauge field itself instead of focusing on the NP Faraday scalars $\Phi_i$. We assume that this gauge field is real. One can then study the four simplest possibilities. With the choice $\mathbf{A}=A(u,r,x)\de u$ we obtain that $\Phi_0=0$, so that the field must be aligned. Considering instead that $\mathbf{A}=A(u,r,x)\de r$ or $\mathbf{A}=A(u,r,x)\de x$ leads to a reduction from four to three independent Maxwell equations. However, the ansatz $\mathbf{A}=A(u,r,x)\de y$ leads to a dramatic simplification, as only a single Maxwell equation survives. Indeed, in this case we get that
\be\label{A_def}
\mathbf{A}=A(u,r,x)\de y,
\q\q
(\text{M}_1)=0=(\text{M}_4),
\q\q
(\text{M}_2)=(\text{M}_3)\eqqcolon(\text{M}),
\ee
where the remaining equation is equivalent to
\be\label{M}
(\text{M})&\q\q2X^2(XYA')'+r^{2p}\Big((\dot{X}Y-X\dot{Y})\partial_rA-2XY\partial_r\big(\dot{A}+U\partial_rA\big)\Big)=0.
\ee
One can note that this simplification mechanism also holds in the geometry where $\Omega=1$ by conformal invariance of the four-dimensional Maxwell equations. Let us also recall that $(X,Y)$ depend only on $(u,x)$ and that $(A,U)$ depend on $(u,r,x)$.

Now that we have found an ansatz for the gauge field which simplifies the Maxwell equations, we can derive the associated $\Phi_i$'s and use them in order to solve the sourced Einstein equations. It turns out that $\Phi_0$ is given by
\be
\Phi_0=i\f{Y\Omega^2\partial_rA}{r^p},
\ee
so that the condition of non-alignment requires $\partial_rA\neq0$. In this case, a further useful simplification is to perform a class I transformation in order to actually set $\Phi_1=0$, followed by a class III transformation (which is actually only a boost) to set $\Phi_0=i\phi_0$ constant. This will guarantee that the non-aligned field is also non-null, and furthermore bring us in the same setting as the calculations of Griffiths \cite{Griffiths:1986vh}. This can be achieved with the parameters
\be\label{type I and III parameters}
L_\text{I}=-\f{XA'}{r^p\partial_rA},
\q\q
L_\text{III}=\phi_0\f{r^p}{Y\Omega^2\partial_rA},
\ee
and the transformations
\be\label{type I}
k\mapsto\tilde{k}=L_\text{III}k,
\q\q
\ell\mapsto\tilde{\ell}=L_\text{III}^{-1}\big(\ell+L_\text{I}(m+\bar{m})+L_\text{I}^2k\big),
\q\q
m\mapsto\tilde{m}=m+L_\text{I}k,
\ee
under which the unique non-trivial Maxwell equation \eqref{M} is invariant. This is well-defined if we assume that the field is non-aligned and $\partial_rA\neq0$. We will discuss the aligned case separately in section \ref{sec:static case} below. After this transformation, we finally arrive at
\be
\Phi_0=i\phi_0,
\q\q
\Phi_1=0,
\q\q
\Phi_2=i\f{Y^2\Omega^4}{\phi_0r^{4p}}\Big(r^{2p}\big(\dot{A}+U\partial_rA\big)\partial_rA-X^2(A')^2\Big),\label{Phi_i}
\ee
where we can also write $\Phi_0=ir^{-p}Y\Omega\tilde{k}^\mu\partial_\mu A$ and $\Phi_2=ir^{-p}Y\Omega\tilde{\ell}^\mu\partial_\mu A$. Furthermore, with this new tetrad we have $\pi=2\alpha$ as in \cite{Griffiths:1986vh}.

Finally, it is important to point out that since we have performed a class I transformation the type D nature of a solution should be checked by computing the invariant $\mathscr{D}=3\Psi_2\Psi_4-2\Psi_3^2$, and not just by looking at the $\Psi$'s. Indeed, in this new frame we can have type D solutions with $\Psi_3$ and $\Psi_4$ non-vanishing but proportional, as we will see below.

\section{Solving the field equations}
\label{sec:solving}

We are now in position to solve the field equations. As a reminder, so far we have started from the tetrad \eqref{type II seed}, chosen the real gauge field $\mathbf{A}=A(u,r,x)\de y$, and then performed the transformation \eqref{type I} under the assumption of non-alignment. Let us look at the field equations one-by-one. We do not display all the formulas since they can be quite lengthy, but they can all be recovered in the ancillary Mathematica file whose structure is explained in appendix \ref{app:mathematica}.

\subsubsection*{$\boldsymbol{(\text{E}_{02})}$ determines $\boldsymbol{U}$ algebraically}

The first interesting feature of our ansatz is that it reduces the field equation $(\text{E}_{02})$ to an equation of the form
\be\label{equation for U}
UY^2\Omega^4(\partial_rA)^2+(\text{terms in $A$, $\Omega$, $X$, $Y$})=0.
\ee
Since from now on we consider that $\partial_rA\neq0$, meaning in particular that the Maxwell field is non-aligned, and since neither $Y$ nor $\Omega$ can vanish, we can solve this equation algebraically for the metric function $U(u,r,x)$.

\subsubsection*{$\boldsymbol{(\text{E}_{01})}$ selects $\boldsymbol{p=0}$ and determines $\boldsymbol{A}$}

Independently from the previous equation and the expression for $U$, equation $(\text{E}_{01})$ is equivalent to
\be
p\big((1-p)\Omega A'+r\Omega'\partial_rA\big)+r^2\big(\partial^2_r\Omega A'-\partial_r\Omega'\partial_rA\big)=0.
\ee
A remarkable property of this equation is that it simply becomes an integrability condition when $p=0$. This is the reason motivating the choice $p=0$, which corresponds to the Kundt seed in the family \eqref{type II seed}. We now focus on this case and leave the RT branch $p=1$ aside. With $p=0$ the equation reduces to the last term on the right. This integrability condition is solved by a gauge field of the form
\be\label{A general solution}
A(u,r,x)=A_1(u)\mathcal{F}\big[\partial_r\Omega\big]+A_0(u),
\ee
where $\mathcal{F}$ can be any functional of $\partial_r\Omega$. For simplicity we will choose the identity $\mathcal{F}=\text{id}$, so that we finally consider $A=A_1\partial_r\Omega+A_0$. Any other choice of functional would a priori lead to a much more complicated expression for $\Omega$ when solving $(\text{E}_{00})$ below, and we could not find a complete resolution of the field equations with such alternative choices.

\subsubsection*{$\boldsymbol{(\text{E}_{00})}$ determines $\boldsymbol{\Omega}$}

Equation $(\text{E}_{00})$ then reduces to
\be
2A_1^2Y^2\Omega^3\partial^2_r\Omega-1=0.
\ee
Solving for $\Omega$ gives a non-polynomial expression in terms of $A$, $Y$, and two free functions appearing as radial integration constants. Instead of using directly this form of the solution, it is actually more convenient for the rest of the resolution below to work with three free functions instead of two, and to impose in exchange a constraint on $Y$. The solution of interest can then be written as
\be\label{Omega and Y}
\Omega(u,r,x)=\sqrt{r^2\Omega_2(u,x)+r\Omega_1(u,x)+\Omega_0(u,x)},
\q\q
Y(u,x)=\f{\sqrt{2}}{A_1\sqrt{4\Omega_0\Omega_2-\Omega_1^2}}.
\ee
Since the discriminant appearing in the denominator of $Y$ should not vanish, we are guaranteed that $\Omega$ cannot reduce to a first degree polynomial in $r$, and therefore that $\partial_rA=A_1\partial^2_r\Omega\neq0$ as required by the condition of non-alignment.

\subsubsection*{$\boldsymbol{(\text{M})}$ is automatically satisfied}

At this stage the unique Maxwell equation \eqref{M} is then automatically satisfied.

\subsubsection*{$\boldsymbol{R=0}$ constrains $\boldsymbol{A_0}$}

The Ricci scalar is given by $R=6\Omega\dot{A}_0/A_1$. Since $\Omega$ cannot be set to a constant for a non-aligned field, we find that the solutions must necessarily have a vanishing cosmological constant, in accordance with Van den Bergh's theorem \cite{VandenBergh:2016ooq}. The requirement that the Ricci scalar be vanishing is then equivalent to $\dot{A}_0=0$, which implies that this free function must be a constant $A_0(u)=a_0$. This constant is then pure gauge and can be set to $a_0=0$ without loss of generality. At this point one can check that we have
\be\label{Griffiths conditions}
\pi=2\alpha,
\q\q
\mu=2\gamma,
\q\q
\beta=0=\epsilon,
\q\q
\Psi_2=\rho\mu-2\tau\alpha,
\ee
exactly as in Griffiths' work \cite{Griffiths:1986vh}.

\subsubsection*{$\boldsymbol{(\text{E}_{11})}$ determines $\boldsymbol{\Omega_0}$}

Equation $(\text{E}_{11})$ has two branches of solutions. In the first one we have $\Omega_2(u,x)=D_0(u)$ only time-dependent and allowed to vanish. In the second one we have $\Omega_2\neq0$ and
\be\label{Omega0}
\Omega_0(u,x)=\f{\Omega_1^2+B_1(u)X^2(\Omega_2')^2}{4\Omega_2},
\ee
where $B_1(u)$ is a free function of time. In order to interpret these two branches, it is interesting to compute the spin coefficient $\pi$, which is given at this point by
\be\label{pi}
\pi=\f{4X\Omega^3\Omega_2'}{\Omega_1^2-4\Omega_0\Omega_2}.
\ee
Up to a non-vanishing rescaling under class III rotations, this expression for $\pi$ is fixed by the fact that we have performed the class I transformation\footnote{We have also performed a class III boost to reach $\Phi_0=i\phi_0$, but this transformation leaves $\pi$ invariant.} \eqref{type I} in order to reach the gauge where $\Phi_1=0$. In particular, when $\Omega_2'=0$ we get that $\pi=0$, which along with \eqref{Griffiths conditions} is the condition imposed in the work of Griffiths \cite{Griffiths:1986vh}. Since we want to exhibit new and inequivalent solutions, we will focus on the case where $\pi\neq0$. This justifies the choice of the branch \eqref{Omega0} as the solution of $(\text{E}_{11})$. With this, using \eqref{Omega and Y} we finally arrive at
\be\label{pi and Y after E11}
\pi=-\f{4\Omega^3}{B_1X\Omega_2'},
\q\q
Y=\f{\sqrt{2}}{\sqrt{B_1}\,A_1X\Omega_2'},
\ee
meaning that we are now forced to consider $\Omega_2'\neq0$ and that $\pi$ can never vanish (unless one allows for singular transformations of parameters and coordinates, in which case the relationship with Griffiths' work may not be clear). This restriction prevents us from taking straightforwardly the limit to Griffiths' work where $\pi=0$ \cite{Griffiths:1986vh}.

\subsubsection*{$\boldsymbol{(\text{E}_{12})}$ and $\boldsymbol{(\text{E}_{22})}$ are the two remaining constraint equations}

We are now finally left with two lengthy constraint equations relating the temporal and angular derivatives of the functions\footnote{Recall that these functions are actually not completely freely specifiable since $A_1$, $B_1$, $X$, and $\Omega_2'$ cannot vanish.}
\be\label{final free functions}
A_1(u),
\q\q
B_1(u),
\q\q
\Omega_1(u,x),
\q\q
\Omega_2(u,x),
\q\q
X(u,x).
\ee
In NP variables, these equations are equivalent to
\bsub\label{final constraints}
\be
(\text{E}_{12})&\q\q\delta\gamma+\gamma(\alpha-3\tau)-\alpha\lambda=0,\label{E12 spin coeffs}\\
(\text{E}_{22})&\q\q\delta\nu-2\Delta\gamma+\nu(3\alpha-\tau)-8\gamma^2-\lambda^2-2\Phi_2\bar{\Phi}_2=0.\label{E22 spin coeffs}
\ee
\esub
Just like in the examples of vacuum RT and Kundt treated above, equation $(\text{E}_{12})$ should be solved before $(\text{E}_{22})$. The former is actually of $1^\text{st}$ order in time derivatives and of $3^\text{rd}$ order in angular derivatives, while the later is of $2^\text{nd}$ order in time derivatives and of $5^\text{th}$ order in angular derivatives. A rewriting of these equations is given in section \ref{sec:time-dep case} below. Fortunately, \eqref{final free functions} provides us with sufficiently many free functions to find solutions to \eqref{final constraints}, thereby obtaining exact solutions. In the static case, it is actually possible to find the most general solutions, as we explain below in section \ref{sec:static case}. The time-dependent case is studied in section \ref{sec:time-dep case}.

For the sake of the example, and before presenting below a more systematic approach to the resolution of the remaining field equations \eqref{final constraints}, let us exhibit data \eqref{final free functions} leading to an exact solution. One can choose for example
\be\label{boxed 1}
\boxed{
\quad
A_1=1,
\q
B_1=\f{1}{(1+bu)^2},
\q
\Omega_1=0,
\q
\Omega_2=(1+bu)x,
\q
X=\sqrt{x}.
\quad
}
\ee
This gives a type D solution when $b=0$, and a new time-dependent type II solution when $b\neq0$.

\subsubsection*{Summary}

Let us end this section with a summary of the various ingredients which are required in order to build an exact solution. For a solution, we need:
\begin{itemize}
\item The line element \eqref{metric} with $p=0$.
\item The conformal factor $\Omega$ given by \eqref{Omega and Y} with $\Omega_0$ given by \eqref{Omega0}.
\item The metric function $U$ determined by \eqref{equation for U} and found in the supplementary material \ref{app:mathematica}.
\item The metric function $Y$ given in \eqref{Omega and Y}.
\item The gauge field $A=A_1\partial_r\Omega$.
\item Any set of data \eqref{final free functions} solving the two equations in \eqref{final constraints}. Examples of such data leading to type II or type D solutions are given throughout the text in the boxed equations numbered \eqref{boxed 1}, \eqref{special K negative}, \eqref{special K positive}, \eqref{boxed 4}, \eqref{boxed 5}, \eqref{boxed 6}, \eqref{boxed 7}, \eqref{boxed 8}.
\end{itemize}

\section{Static case}
\label{sec:static case}

Although we were not able to find an algorithm to classify all the branches of solutions to \eqref{final constraints} given the data \eqref{final free functions}, it is easy to find simplifying assumptions under which the equations can be solved. We now give explicit examples leading to both type II and type D spacetimes.

In the static case, i.e. when the remaining free functions do not depend on time, one can actually significantly simplify the two constraint equations \eqref{final constraints}. First, let us rewrite the data \eqref{final free functions} in the static case as
\be
A_1(u)\to a_1,
\q\q
B_1(u)\to b_1,
\q\q
\Omega_1(x),
\q\q
\Omega_2(x),
\q\q
X(x).
\ee
Using the chain rule for $\Omega_2$ to denote $\de/\de\Omega_2=(\Omega_2')^{-1}\de/\de x$ and recalling that we have $\Omega_2'\neq0$, after dividing by factors which can never vanish, equation \eqref{E12 spin coeffs} simply reduces to
\be\label{E12 static}
(\text{E}_{12})&\q\q\f{\de^3\Omega_1}{\de\Omega_2^3}=0.
\ee
This is solved by writing
\be\label{static Omega 1 solution}
\Omega_1(x)=c_0+c_1\Omega_2(x)+c_2\Omega_2(x)^2,
\ee
where $c_0$, $c_1$, and $c_2$ are genuine constants. After using this, a similar simplification then occurs for the remaining equation \eqref{E22 spin coeffs}, which becomes equivalent to
\be\label{E22 static}
(\text{E}_{22})&\q\q\f{\de}{\de\Omega_2}\left(X^2(\Omega_2')^2\f{\de^3\Omega_0}{\de\Omega_2^3}\right)=0,
\ee
where $\Omega_0$ is determined as in \eqref{Omega0}.

It is now interesting to notice that the combination $X\Omega_2'$ appears in this equation and also in \eqref{Omega0} and \eqref{pi and Y after E11}. The rewriting in terms of derivatives with respect to $\Omega_2$ suggests to introduce the new coordinate $\tilde{x}\coloneqq\Omega_2(x)$. If we also define $\tilde{X}(\tilde{x})\coloneqq X\Omega_2'$, the metric \eqref{metric} becomes
\be
\de s^2=\f{1}{\Omega^2}\left(2U\de u^2-2\de u\,\de r+\f{\de\tilde{x}^2}{2\tilde{X}^2}+\f{\de y^2}{2Y^2}\right),
\ee
where all the functions now depend on $(u,r,\tilde{x})$. This shows that $\Omega_2(x)$ is pure gauge (recall however that we still need $\Omega_2'\neq0$). For what follows, instead of using $\Omega_2$ as the new coordinate $\tilde{x}$, we will instead use the gauge freedom in $\Omega_2$ to set
\be\label{static Omega 2 solution}
\Omega_2(x)=d_0+d_1x.
\ee
The reason behind this choice is that it will enable us to recover the Van den Bergh--Carminati (VdBC) solutions as special cases below. Now, equation \eqref{E22 static} reduces to
\be\label{E22 static and gauge Omega2}
(\text{E}_{22})&\q\q\big(X^2\Omega_0'''\big)'=0=\big((4\Omega_0\Omega_2-\Omega_1^2)\Omega_0'''\big)',
\ee
where the prime $'$ still denotes $\partial_x$. Although this looks very compact, it is a complicated quartic and 4$^\text{th}$ order ODE for $X$. On the RHS we have rewritten it in terms of $\Omega_0$. Integrating and denoting the resulting constant by $K$, we get
\be\label{final Omega 0 EOM}
(\text{E}_{22})&\q\q(4\Omega_0\Omega_2-\Omega_1^2)\Omega_0'''=K.
\ee
Unfortunately, this cannot be solved in general for $\Omega_0$ after using \eqref{static Omega 1 solution} and \eqref{static Omega 2 solution}. There are however two particular cases which can be solved. First, when $K\neq0$, one can find solutions by assuming a power series behavior for $\Omega_0$. Second, when $K=0$, one can show that the generic solutions are type D and actually reduce to the VdBC family. We now present these two cases.

\subsection{Type II solutions}
\label{sec:static type II}

Let us assume that the solution to \eqref{final Omega 0 EOM} can be written as
\be\label{Omega 0 expansion}
\Omega_0=\tilde{x}^n\sum_{i=0}^\infty e_i\tilde{x}^i,
\ee
where the integer $n$ is to be determined, where the $e_i$'s are constants, and where $\tilde{x}=\Omega_2=d_0+d_1x$. Indeed, it turns out to be simpler to perform the subsequent analysis when expanding the functions in terms of $\tilde{x}$. With this ansatz, the three terms involved in \eqref{final Omega 0 EOM} are given by
\bsub
\be
(1)\q\q&4\Omega_0\Omega_2\Omega_0'''=4d_1^3e_0^2n(n-1)(n-2)\tilde{x}^{2n-2}+\mathcal{O}(\tilde{x}^{2n-1}),\\
(2)\q\q&\Omega_1^2\Omega_0'''=d_1^3e_0c_0^2n(n-1)(n-2)\tilde{x}^{n-3}+\mathcal{O}(\tilde{x}^{n-2}),\\
(3)\q\q&K.
\ee
\esub
One can determine the admissible values of $n$ by looking at the combinations of terms which can dominate. Let us consider the various case.
\begin{itemize}
\item (1) and (2) are dominant. This is possible when $2n-2=n-3$, i.e. for $n=-1$. Since the coefficients in (1) and (2) are then non-vanishing, this case is admissible.
\item (2) and (3) are dominant. This is possible when $n=3$. However, since constant, linear, and quadratic terms can be added to \eqref{Omega 0 expansion} without changing the dominant order of $\Omega_0'''$, the case $n=3$ where (2) is dominated by $6d_1^3c_0^2e_0$ can actually be viewed as being equivalent to the case $n=0$ where (2) is dominated by $6d_1^3c_0^2e_3$.
\item (1) and (3) are dominant. This is possible when $n=1$. In this case however, the coefficient of the term (1) is vanishing, so this requires $K=0$ as well. We will treat this case in detail in section \ref{sec:static type D} below, and show that it leads to the type D solutions.
\end{itemize}
When $K\neq0$ we therefore have only two non-trivial solutions of the form \eqref{Omega 0 expansion}, obtained for $n=0$ and $n=-1$. Let us study them separately.

\subsubsection*{Case $\boldsymbol{K\neq0}$ and $\boldsymbol{n=0}$}
\label{sec:case n=0}

We start with the case $n=0$ since it will reproduce the charged $C$-metric (which we can also think of as accelerating Reissner--Nordstr\"om) and Schwarzschild--Bertotti--Robinson spacetimes as subcases. Our goal is to find the coefficients $e_i$ recursively. By relabelling the dummy summation indices, using the Cauchy product formula, and defining $e_{i<0}=0$ and $c_{i>2}=0$, we can write
\bsub
\be
\Omega_0'''&=\sum_{i=3}^\infty d_1^3i(i-1)(i-2)e_i\tilde{x}^{i-3}=\sum_{i=0}^\infty d_1^3(i+3)(i+2)(i+1)e_{i+3}\tilde{x}^i,\\
\Omega_2\Omega_0&=\sum_{i=0}^\infty e_i\tilde{x}^{i+1}=\sum_{i=0}^\infty e_{i-1}\tilde{x}^i,\\
\Omega_1&=\sum_{i=0}^\infty c_i \tilde{x}^i,\\
4\Omega_2\Omega_0-\Omega_1^2&=\sum_{i=0}^\infty\Big(4e_{i-1}-\sum_{k=0}^ic_kc_{i-k}\Big)\tilde{x}^i.
\ee
\esub
Equation \eqref{final Omega 0 EOM} then takes the form
\be
\sum_{i=0}^\infty\sum_{j=0}^i\Big(4e_{j-1}-\sum_{k=0}^jc_kc_{j-k}\Big)d_1^3(i-j+3)(i-j+2)(i-j+1)e_{i-j+3}\tilde{x}^i=K.
\ee
For $i=0$ we only get constant terms, and this determines
\be\label{e_3_sol}
e_3=-\f{K}{6d_1^3c_0^2}.
\ee
For $i>0$ we then need to impose the vanishing of the coefficients of $\tilde{x}^i$. By isolating the term $j=0$ in the sum, we can extract the highest coefficient
\be\label{e_i+3_gen}
e_{i+3}=\f{1}{c_0^2(i+3)(i+2)(i+1)}\left[\sum_{j=1}^i\bigg(4e_{j-1}-\sum_{k=0}^jc_kc_{j-k}\bigg)(i-j+3)(i-j+2)(i-j+1)e_{i-j+3}\right],
\ee
which can then be used recursively to find all the coefficients $e_{i>3}$. At the end of the day, the final solution for $n=0$ depends only on the 4 constants $(e_0,e_1,e_2,K)$. In the limit $K=0$ we get that $\Omega_0$ is quadratic. Indeed, in this case \eqref{e_3_sol} gives that $e_3=0$, and then \eqref{e_i+3_gen} can be used to show by induction that $e_{i>3}=0$. We come back to this case in section \ref{sec:static type D} below.

In general, for $K\neq0$ the series determining the solution \eqref{Omega 0 expansion} is infinite. However, it truncates to a finite number of terms when
\be
\sum_{j=1}^i\bigg(4e_{j-1}-\sum_{k=0}^jc_kc_{j-k}\bigg)=0.
\ee
Let us look at this condition for different values of $i$. For $i=1$ it gives $e_0=c_0c_1/2$. For $i=2$ it gives $e_1=(2c_0c_2+c_1^2)/4$. For $i=3$, remembering that we set $c_{i>2}=0$, it gives $e_2=c_1c_2/2$. For $i=4$ it gives $e_3=c_2^2/4$, which determines
\be\label{K negative}
K=-\f{3}{2}c_0^2c_2^2d_1^3.
\ee
After this, we can use \eqref{e_i+3_gen} to show that $e_{i>3}=0$. We finally arrive at the expression
\be
\Omega_0=\f{1}{2}\left(c_0c_1+\f{1}{2}(2c_0c_2+c_1^2)\tilde{x}+c_1c_2\tilde{x}^2+\f{c_2^2}{2}\tilde{x}^3\right),
\ee
which can be used with \eqref{Omega0} to determine $X(x)$. At the end of the day, we find that this $X$ is constant, and that the full type II solution is determined by the data
\be\label{special K negative}
\boxed{
\quad
a_1,
\q
b_1,
\q
\Omega_1=c_0+c_1\Omega_2+c_2\Omega_2^2,
\q
\Omega_2=d_0+d_1x,
\q
X=i\f{c_0}{d_1\sqrt{b_1}}.
\quad
}
\ee
Note that the imaginary expression for $X$ produces a relative minus sign in the metric \eqref{metric}. In order to keep the signature unchanged, we assume that in this special case $b_1$ is negative, as in sections \ref{sec:special K negative} and \ref{sec:special K positive} below.

\subsubsection*{Case $\boldsymbol{K\neq0}$ and $\boldsymbol{n=-1}$}
\label{sec:case n=-1}

Let us now study the case $n=-1$. The LHS of \eqref{final Omega 0 EOM} has terms with various powers of $\tilde{x}$ and a constant term, while the RHS only has the constant term $K$. By matching the coefficients of the terms of order $\tilde{x}^{-4}$, $\tilde{x}^{-3}$, $\tilde{x}^{-2}$, $\tilde{x}^{-1}$, $\tilde{x}^0$, we obtain respectively
\be
e_0=\f{c_0^2}{4},
\q\
e_1=\f{c_0c_1}{2},
\q\
e_2=\f{1}{4}(2c_0c_2+c_1^2),
\q\
e_3=\f{c_1c_2}{2},
\q\
e_4=\f{c_2^2}{4}-\f{K}{6d_1^3c_0^2}.
\ee
With this, we then find that we can write
\bsub
\be
\Omega_0&=\f{\Omega_1^2}{4\Omega_2}-\f{K}{6d_1^3c_0^2}\tilde{x}^3+\sum_{i=0}^\infty e_{i+5}\tilde{x}^{i+4}=\f{\Omega_1^2}{4\Omega_2}+\sum_{i=0}^\infty\tilde{e}_{i+4}\tilde{x}^{i+3},\\
\Omega_0'''&=\f{3}{2}d_1^3\left(c_2^2-\f{c_0^2}{\tilde{x}^4}\right)+\sum_{i=0}^{\infty}d_1^3(i+3)(i+2)(i+1)\tilde{e}_{i+4}\tilde{x}^i,\\
4\Omega_2\Omega_0-\Omega_1^2&=\sum_{i=0}^\infty4\tilde{e}_{i+4}\tilde{x}^{i+4}=\sum_{i=4}^\infty4\tilde{e}_i\tilde{x}^i,
\ee
\esub
where we have introduced $\tilde{e}_4\coloneqq e_4-c_2^2/4$ and $\tilde{e}_{i>4}=e_i$. Equation \eqref{final Omega 0 EOM} then takes the form
\be\label{Omega_0_eq_n=-1_expan}
\sum_{i=4}^\infty\left(6d_1^3c_2^2\tilde{e}_i+\sum_{j=4}^i4d_1^3(i-j+3)(i-j+2)(i-j+1)\tilde{e}_j\tilde{e}_{i-j+4}\right)\tilde{x}^i-\sum_{i=0}^\infty6d_1^3c_0^2\tilde{e}_{i+4}\tilde{x}^i=K,
\ee
where we have used the Cauchy product formula for power series with different lower bounds, i.e.
\be
\left(\sum_{i=n}^\infty a_i\tilde{x}^i\right)\left(\sum_{i=m}^\infty b_i\tilde{x}^i\right)=\sum_{i=n+m}^\infty\left(\tilde{x}^i\sum_{j=n}^{i-m}a_jb_{i-j}\right).
\ee
Several things can be learned from the expression \eqref{Omega_0_eq_n=-1_expan}. By looking at the constant term, one finds consistently that $\tilde{e}_4=-K/(6d_1^3c_0^2)$. Then, one can see that the terms with $i=1,2,3$ in the second sum are not compensated by the first sum, meaning that one must set $\tilde{e}_5=\tilde{e}_6=\tilde{e}_7=0$. For $i\geq4$, we then find the recursion relation which determines the coefficients as
\be
\tilde{e}_{i+4}=\tilde{e}_i\f{c_2^2}{c_0^2}+\f{2}{3c_0^2}\sum_{j=4}^i(i-j+3)(i-j+2)(i-j+1)\tilde{e}_j\tilde{e}_{i-j+4}.
\ee
This gives for example
\be
\tilde{e}_8=e_8=\f{K}{18c_0^6d_1^6}\big(2K-3c_0^2c_2^2d_1^3\big).
\ee
Using the recursion relation further, one finds that only the terms with $i=4j$ and $j\in\mathbb{N}$ survive.

As in the case $n=0$, it is natural to ask whether the series determining $\Omega_0$ can truncate to a finite number of terms. This is actually possible if $\tilde{e}_8=0$, since this will then imply that all the higher powers must vanish as well. This condition can be met if
\be\label{K positive}
K=\f{3}{2}c_0^2c_2^2d_1^3,
\ee
which is exactly minus the value of $K$ obtained in the previous case \eqref{K negative}. In this case, we find that $\Omega_0$ is given by
\be
\Omega_0=\f{\Omega_1^2}{4\Omega_2}-\f{c_2^2}{4}\tilde{x}^3,
\ee
from which we can then reconstruct $X(x)$. At the end of the day, we find that the full type II solution is determined by the data
\be\label{special K positive}
\boxed{
\quad
a_1,
\q
b_1,
\q
\Omega_1=c_0+c_1\Omega_2+c_2\Omega_2^2,
\q
\Omega_2=d_0+d_1x,
\q
X=i\f{c_2\Omega_2^2}{d_1\sqrt{b_1}},
\quad
}
\ee
where one should note once again the imaginary nature of $X$. It is interesting that this solution only differs from \eqref{special K negative} in the expression for $X$.

\subsubsection[Special case with $K<0$]{Special case with $\boldsymbol{K<0}$}
\label{sec:special K negative}

We now discuss the special solution of equation \eqref{final Omega 0 EOM} that corresponds to the case $K<0$ given by \eqref{K negative}. In this case the data describing the solution is given by \eqref{special K negative}, and in particular the resulting function $X$ is constant. The function $Y$ is also constant, and we have
\be\label{negative K X Y}
X=i\f{c_0}{d_1\sqrt{b_1}},
\q\q
Y=-i\f{\sqrt{2}}{a_1c_0}.
\ee
Both functions are imaginary, and there are two potential ways to resolve this issue. One can either perform a double Wick rotation $x\to ix$ and $y\to iy$ to restore the signature, or instead assume that $b_1<0$ and Wick rotate only $y\to iy$. However, since the metric functions $\Omega$ and $U$ depend on $x$, we have to discard the first possibility in order to avoid complexifying the metric. We therefore choose the second option\footnote{Notice that the Wick rotation complexifies the 4-potential. To restore a real 4-potential, one has to perform a reflection defined by $(r,u,c_1,d_0,d_1)\to(-r,-u,-c_1,-d_0,-d_1)$. This transformation does not change the function $U$, but leads to a reflection $\Omega^2\to-\Omega^2$. Since $A$ is proportional to $\partial_r\Omega$, this transformation adds an additional factor of $i$ to the 4-potential, which then becomes real. The only drawback of this transformation is that it changes the signature to $(+,-,-,-)$. However, in the main part of the work we do not perform this reflection to stay with the usual signature.}. Concretely, this can be done by implementing the change of coordinates $(x,y)\to(x',y')$ defined by
\be
x=\f{\sqrt{2}c_0}{d_1\sqrt{|b_1|}}x',
\q\q
y=i\f{2}{a_1c_0}y'.
\ee
With this, the $xy$ sector of the metric \eqref{metric} becomes $\de x'^2+\de y'^2$, which is the two-dimensional flat space $\mathbb{R}^2$. In order to interpret this spacetime, let us consider some of its properties and go back to the initial coordinates for a moment. The spacetime is of algebraic type II, with a value of the type D invariant given by
\be
\mathscr{D}=-\f{9c_0^4c_2^2}{256b_1^3\phi_0^2}\big(c_1+2 r+c_2(d_0+d_1 x)\big)^5\Big(2c_0+(d_0+d_1 x)\big(c_1+2r+c_2(d_0+d_1x)\big)\Big).
\ee
One can therefore see that the spacetimes becomes type D only when $c_0=0$ or $c_2=0$.

\subsubsection*{Case $\boldsymbol{c_0=0}$, the charged $\boldsymbol{AIII}$-metric}

Generically, the Maxwell field is non-aligned. However, by computing the parameter $L_\text{III}$ which we have defined in \eqref{type I and III parameters} and used to set $\Phi_0=i\phi_0$ constant, one finds that $L_\text{III}^{-1}\propto c_0$. This means that if we undo this type III transformation the limit $c_0=0$ gives an aligned field with $\Phi_0=0$. The solution with flat topology and aligned field is known and corresponds to the so-called charged $AIII$-metric \cite{Griffiths:2009dfa} (see section 9.1.2 there). In order to recover the standard form of this metric, let us change to the $(x',y')$ coordinates. If we then take the limit $c_0\to 0$, the metric functions become
\be\label{charged AIII Omega U}
\Omega^2=\f{d_0}{4}(c_1+c_2d_0+2r)^2,
\q\q
U=-\f{1}{16b_1}(c_1-3c_2d_0+2 r)(c_1+c_2d_0+2r)^3.
\ee
By performing the change of coordinates
\be
u=\sqrt{d_0}\,\hat{u},
\q\q
r=\f{\hat{r}}{\sqrt{d_0}}-\f{c_1+c_2 d_0}{2},
\ee
the metric functions become
\be
\Omega=\hat{r},
\q\q
U=\f{\big(2c_2d_0^{3/2}-\hat{r}\big)\hat{r}^3}{b_1d_0^2}.
\ee
Finally, if we change the coordinates as
\be
\hat{u}=t+\f{1}{d_0}\int\f{\de\hat{r}}{2U},
\q\q
\hat{r}=\f{1}{\tilde{r}},
\ee
the metric becomes
\be
\de s^2=-f\de t^2+f^{-1}\de\tilde{r}^2+\tilde{r}^2(\de x'^2+\de y'^2),
\ee
where
\be
f=-\f{2m}{\tilde{r}}+\f{q^2}{\tilde{r}^2},
\q\q
q^2=\f{2}{b_1d_0},
\q\q
m=\f{2c_2\sqrt{d_0}}{b_1}.
\ee
This is exactly a charged version of the $AIII$-metric \cite{Griffiths:2009dfa}.

\subsubsection*{Case $\boldsymbol{c_2=0}$, a flat Van den Bergh--Carminati subset}

The second case corresponds to $c_2=0$. In this case the spacetime is of type D but has a non-aligned electromagnetic field. If we stay in $(x,y)$ coordinates, the metric functions are given by
\be\label{negative K Omega U}
\Omega^2=\f{1}{4}(c_1+2r)\big(2c_0+(c_1+2r)(d_0+d_1x)\big),
\q\q
U=-\f{(c_1+2r)^4}{16b_1}.
\ee
Moreover, if we undo the type I and type III Lorentz transformations \eqref{type I and III parameters} for this spacetime, the explicit calculations show that we have $\kappa=\sigma=\lambda=\nu=0$. All the type D static spacetimes with a non-aligned field satisfying these conditions were found by Van den Bergh and Carminati \cite{VandenBergh:2020lvf}. This means that the case which we are studying here has to be contained in the VdBC class. However, the VdBC solution in its original form is not adapted for the description of the flat topology, and in order to relate it to the $c_2=0$ limit which we are studying here, a singular limit has to be taken. We postpone this investigation to section \ref{sec:static type D}, where we propose an alternative parametrization of the whole VdBC class that allows us to smoothly perform the corresponding limit.

\subsubsection*{General case}

In summary, the analysis of the limiting cases allows us to give an interpretation of the special type II solution with $K<0$. When $c_0=0$ we recover the charged $AIII$-metric, while for $c_2=0$ we recover a subcase of the VdBC solution with flat topology. This means that the type II solution with $K<0$ can be interpreted as a type II generalization of the flat VdBC solution.

\subsubsection[Special case with $K>0$]{Special case with $\boldsymbol{K>0}$}
\label{sec:special K positive}

We now discuss the special solution of equation \eqref{final Omega 0 EOM} that corresponds to the case $K>0$ given by \eqref{K positive}. In this case the data describing the solution is given by \eqref{special K positive} and we have
\be
X=i\f{c_2(d_0+d_1x)^2}{d_1\sqrt{b_1}},
\q\q
Y=-i\f{\sqrt{2}}{a_1c_2(d_0+d_1x)^2}.
\ee
As in section \ref{sec:special K negative} above, we see that these metric functions are both complex. To restore the correct signature, we use the same argument as above and assume that $b_1$ is negative together with a Wick rotation of $y$. To understand the meaning of the resulting spacetime, let us first inspect the $(xy)$ part of the metric. If one performs the transformation
\be
x=\sqrt{\f{|b_1|}{2}}\f{1}{d_1c_2x'}-\f{d_0}{d_1},
\q\q
y=i\f{4c_2}{a_1b_1}y',
\ee
the ``angular'' metric becomes
\be
\de s_{xy}^2=\f{\de x^2}{X^2}+\f{\de y^2}{Y^2}=\de x'^2+\f{1}{x'^4}\de y'^2.
\ee
This is known as the $\alpha$-Grushin plane with $\alpha=2$, see \cite{Borza2022,Borza2025} and the references therein. The metric functions in this case are given by
\bsub
\be
\Omega^2&=\left(\f{c_0}{2}+\f{|b_1|}{4c_2x'^2}-\f{(c_1+2r)\sqrt{2|b_1|}}{8c_2x'}\right)(c_1+2r)-\f{c_0\sqrt{2|b_1|}}{4x'}-\f{c_0^2c_2x'}{2\sqrt{2|b_1|}},\\
U&=\f{(c_1+2r)^4}{16|b_1|}-\f{3c_0c_2(|b_1|+c_0c_2x'^2)}{4|b_1|^2}(c_1+2r)^2+\f{c_0^2c_2^2x'(3|b_1|+2c_0c_2x'^2)}{\sqrt{2}|b_1|^{5/2}}(c_1+2r)\cr
&\pe+\f{c_0^2c_2^2\big(|b_1|^2-6c_0c_2|b_1|x'^2-3c_0^2c_2^2x'^4\big)}{4|b_1|^3}.
\ee
\esub
This spacetime is of type II, as can be checked by computing the invariant $\mathscr{D}$, which however we do not provide because of its length. Also, we do not provide a further detailed analysis of this spacetime here because of the ``exotic'' nature of its $(xy)$ sector.

\subsection[Type D solutions, $K=0$ is Van den Bergh--Carminati]{Type D solutions, $\boldsymbol{K=0}$ is Van den Bergh--Carminati}
\label{sec:static type D}

When $K=0$ the remaining equation \eqref{final Omega 0 EOM} reduces to $\Omega_0'''=0$, so $\Omega_0$ has to be quadratic in $x$. From \eqref{Omega0} we then obtain that $X^2$ is quartic in $x$. For the computations and the limits taken below, it is convenient to write this quartic in the factorized and over-parametrized form
\be\label{X_for_K=0}
X^2=(f_0+f_1x+f_2 x^2)(g_0+g_1x+g_2x^2).
\ee
By inserting this into $\Omega_0'''=0$, we obtain the two conditions
\be\label{coefs_constr}
g_1=\f{d_1}{b_1d_0}\left(g_0 b_1-\f{c_2^2d_0^2}{f_2}+\f{c_0^2}{f_2 d_0^2+f_0 d_1^2-f_1 d_0 d_1}\right),
\q\q
g_2=-\f{c_2^2d_1^2}{b_1f_2 },
\ee
and $\Omega_0$ is then quadratic in $x$ as expected.

The resulting exact solutions posses interesting properties. First of all, one can check that the function $U$ depends only on $r$ and not on $x$. Second, $\Omega^2$ contains second degree polynomials in $r$ and $x$. Third, and perhaps most importantly, the solutions are of algebraic type D. These properties are similar to those appearing in the solutions found by Van den Bergh and Carminati \cite{VandenBergh:2020lvf}, which we can therefore suspect to be equivalent to our branch for $K=0$ in the static case. This turns out to indeed be the case. In order to show the equivalence with VdBC, we first need to perform the change of coordinates from $(u,r,x,y)$ to $(\tau,q,p,z)$ defined by
\be
u=\f{\tau}{q_1}+\int\f{\de r}{2U},
\q\q
r=q_1q-q_0,
\q\q
x=p_1p-p_0,
\q\q
y=\f{2\sqrt{2}}{a_1p_1d_1\sqrt{b_1}}z.
\ee
After this transformation the line element becomes
\be
\de s^2=\f{1}{\Omega^2}\left(-\xi^2\de\tau^2+\f{\de q^2}{\xi^2}+\f{\de p^2}{\zeta^2}+\zeta^2\de z^2\right),
\q\q
\xi^2=-\f{2U}{q_1^2},
\q\q
\zeta^2=\f{2X^2}{p_1^2}.
\ee
Our task is now to show that for the proper relations between the free parameters the functions entering this metric are the same as for the VdBC solutions \cite{VandenBergh:2020lvf}. These relations actually depend on whether $c_2$ in \eqref{static Omega 1 solution} is vanishing or not, so we have to distinguish these two cases.

Let us start with the case $c_2\neq0$. This corresponds to the case called $hj\neq0$ in \cite{VandenBergh:2020lvf}. The map between this reference and our solution is obtained by setting
\be\label{VdB_coefs_trans}
\begin{gathered}
q_0=\f{c_1}{2},
\q\
q_1=c_2^{1/3},
\q\
p_1=-\f{1}{d_1c_2^{2/3}},
\q\
b_1=8c_2^{2/3},\\
p_0=\f{f_1}{4f_2}+\f{d_0}{4d_1}-\f{f_2}{4d_0d_1c_2^2}\left(8g_0c_2^{2/3}+\f{c_0^2}{f_0d_1^2+f_2d_0^2-f_1d_0d_1}\right).
\end{gathered}
\ee
With this, the metric functions become
\bsub
\be\label{hj_neq_0_funcs}
\Omega^2&=qp^2-pq^2-\f{1}{2}P(q-p)^2+2\Sigma_0(q-2p)+2\Xi_0(p-2q)+Q,\\
\xi^2&=+\f{q^4}{4}+3\Xi_0q^2-q\big(P(\Sigma_0+\Xi_0\big)+Q\big)+(2\Sigma_0-\Xi_0)^2+\f{QP}{2},\\
\zeta^2&=-\f{p^4}{4}+3\Sigma_0p^2+p\big(P(\Sigma_0+\Xi_0)-Q\big)-(2\Xi_0-\Sigma_0)^2-\f{QP}{2},
\ee
\esub
where $(P,Q,\Sigma_0,\Xi_0)$ have lengthy expressions which we do not display here. At the end of the day, we obtain exactly the metric (85) of \cite{VandenBergh:2020lvf} with the metric functions (82)--(84) if $\Omega^2=N$ and $k=\sqrt{2}$ for the case $e=1$. The complementary case $e=-1$ can be obtained by the redefinition $\Xi_0\to-\Xi_0$, as shown in \cite{Ovcharenko:2026byw}.

Let us now consider the case $c_2=0$. This corresponds to $hj=0$ in \cite{VandenBergh:2020lvf}. More specifically, the case $j=0$ can be obtained by setting
\be
\begin{gathered}
q_0=\f{c_1}{2},
\q\quad
q_1=\f{\sqrt{b_1}}{2\sqrt{2}},
\q\quad
p_1=-\f{1}{d_1q_1^2},\\
p_0=\f{f_1}{3f_2}+\f{d_0}{3d_1}\left(1-\f{c_0^2}{c_0^2+8g_0q_1^2(f_0d_1^2+f_2d_0^2-f_1d_0d_1)}\right).
\end{gathered}
\ee
After this transformation, the metric functions can be written as
\bsub
\be\label{j_0_funcs}
\Omega^2&=\left(\f{6\Xi_0}{\Sigma_0}-p\right)q^2-\f{\Sigma_0}{3}p^2+\f{3Q}{\Sigma_0}q-2\Xi_0p+P-\f{12\Xi_0^2}{\Sigma_0},\\
\xi^2&=\f{q^4}{4}+3\Xi_0q^2+qQ+\f{P\Sigma_0}{3}-3\Xi_0^2,\\
\zeta^2&=\f{\Sigma_0}{3}p^3-pP+\f{3}{4\Sigma_0^2}\big(8P\Sigma_0\Xi_0-96\Xi_0^3-3Q^2\big),
\ee
\esub
which is exactly equations (104)--(106) of \cite{VandenBergh:2020lvf}. As in the case $hj\neq0$, the expressions for $(P,Q,\Sigma_0,\Xi_0)$ are lengthy and not displayed here. Finally, the case $h=0$ is complementary to the case $j=0$ and can be obtained from it by the transformation (44) in \cite{VandenBergh:2020lvf}.

We have therefore obtained that the static solutions with $K=0$ are diffeomorphic to the spacetimes found by VdBC. The only question remaining is that of the counting of the free parameters. Here our solution seems to have the 10 free parameters $(a_1,c_0,c_1,c_2,d_0,d_1,f_0,f_1,f_2,g_0)$ when $hj\neq0$, and similarly with $c_2$ replaced by $b_1$ when $hj=0$, while the VdBC solution in its original form only has $(P,Q,\Sigma_0,\Xi_0)$ as the free parameters. This is in fact consistent since 6 out of our 10 parameters are actually related to gauge freedom. This freedom is contained in the choice of $(d_0,d_1)$, as discussed above \eqref{static Omega 2 solution}. Furthermore, since all the metric functions are quadratic polynomials in $q$ and $p$, another 4 additional parameters can be set to any value by the residual change of coordinates $q\to\bar{q}_1\bar{q}+\bar{q}_0$ and $p\to\bar{p}_1\bar{p}+\bar{p}_0$. We are thus left with only 4 independent parameters, thereby matching the results of Van den Bergh and Carminati.

The physical interpretation of the VdBC solution became clear only recently. It was shown in \cite{Ovcharenko:2026byw,Furugori:2026qbb} that this spacetime represents a black hole of mass $m$ with magnetic charge $q$ (which should not be confused with the coordinate introduced above), pulled by a string with acceleration $\alpha$, and placed in an external magnetic field $B$. In the limit $B\to0$, this spacetime reduces to the charged $C$-metric spacetime. In the limit $(m,q,\alpha)\to0$, it reduces instead to the Bertotti--Robinson spacetime that represents a universe immersed in an uniform external magnetic field, or equivalently the near-horizon limit of an extremal Reissner--Nordstr\"om black hole.

Before closing this section, we would like to discuss how these two important subcases can be obtained from our type D solutions. For this, we use the aforementioned gauge freedom in the choice of coordinates to set $f_1=0$. We then also set $f_2=\epsilon f_0$, where the relative sign $\epsilon=\pm1$ defines the topology of the horizon. Namely, $\epsilon=-1$ corresponds to spherical topology while $\epsilon=+1$ corresponds to hyperbolic topology\footnote{An alternative way of parametrizing the hyperbolic topology is discussed in appendix \ref{sec:hyperbolic VdBC}.}. Let us, for definiteness, choose the case $\epsilon=-1$ of spherical topology. With the rest of the coordinate freedom we also set $f_0=1/(2g_0)$. At this point the line element is
\be\label{spherical VdBC intermediary}
\de s^2=\f{1}{\Omega^2}\left(2U\de u^2-2\de u\,\de r+\f{\de x^2}{2X^2}+\f{1}{4}b_1a_1^2d_1^2X^2\de y^2\right),
\ee
with $X$ given by \eqref{X_for_K=0} and \eqref{coefs_constr}, and with the above gauge conditions on $(f_0,f_1,f_2)$. We can now study the two subcases.

\subsubsection[Spherical topology, the charged $C$-metric]{Spherical topology, the charged $\boldsymbol{C}$-metric}
\label{sec: charged C metric}

In order to obtain this spacetime, we first trade the three constant parameters $(b_1,c_0,c_2)$ for $(\alpha,q,m)$ by redefining
\be
b_1=\f{2}{d_0q^2},
\q\q
c_0=\alpha\f{d_0^{3/2}}{d_1}+m\f{\sqrt{d_0}}{q^2},
\q\q
c_2=-\f{\alpha}{d_1\sqrt{d_0}}.
\ee
We then perform a change of coordinates from $(u,r,x,y)$ to $(\hat{u},\hat{r},x,\hat{y})$ defined by
\be
u=\sqrt{d_0}\,\hat{u},
\q\q
r=\f{\hat{r}}{\sqrt{d_0}}-\f{m}{2q^2\sqrt{d_0}}-\f{c_1}{2},
\q\q
y=\f{2\sqrt{2}}{a_1d_1\sqrt{b_1}}\hat{y}.
\ee
By taking the limit $d_1\to0$, we then obtain that the metric functions simplify to
\be
\Omega=\hat{r}-\alpha x,
\quad\!
U=\f{1}{2d_0}(1-2m\hat{r}+q^2\hat{r}^2)(\alpha^2-\hat{r}^2),
\quad\!
X^2=\f{1}{2}(1-x^2)(1-2\alpha mx+\alpha^2q^2x^2).
\ee
Finally, we perform the change of coordinates given by
\be
\hat{u}=t+\f{1}{d_0}\int\f{\de\hat{r}}{2U},
\q\q
\hat{r}=\f{1}{\tilde{r}}.
\ee
This puts the metric in the form
\be
\de s^2=\f{1}{\Omega^2}\left(-f\de t^2+f^{-1}\de\tilde{r}^2+\tilde{r}^2\left(\f{\de x^2}{P}+P\de\hat{y}^2\right)\right),
\ee
where
\be
\Omega=1-\alpha\tilde{r}x,
\q\q
f=(1-\alpha^2\tilde{r}^2)\left(1-\f{2m}{\tilde{r}}+\f{q^2}{\tilde{r}^2}\right),
\q\q
P=2X^2.
\ee
This is precisely the charged $C$-metric spacetime.

Before going further it is important to comment on the fate of the electromagnetic field. Indeed, recall that our whole class of solutions was obtained in a frame in which $\Phi_1=0$ and $\Phi_0=i\phi_0$ is constant, as in \eqref{Phi_i}. It may therefore seem contradictory to obtain the charged $C$-metric as a subcase within this class, since this solution has an aligned electromagnetic field. This apparent contradiction comes from the fact that the null frame which has been used to reach the conditions \eqref{Phi_i} becomes singular in the limit $d_1\to0$ which we have used. Therefore, instead of looking at the Faraday scalars, it is best to look at invariant quantities such as $F_{\mu\nu}F^{\mu\nu}$. It turns out that this quantity has a well-defined limit when $d_1\to0$, which is
\be
F_{\mu\nu}F^{\mu\nu}=8(\Phi_0\Phi_2-\Phi_1^2)=\f{2q^2}{\tilde{r}^4}\Omega^4,
\ee
in agreement with the expected result for the charged $C$-metric or accelerating Reissner--Nordstr\"om.

\subsubsection{Spherical topology, Schwarzschild--Bertotti--Robinson}
\label{sec: Schwarzschild BR}

In order to obtain this spacetime, we first redefine the constant parameters as
\be
\begin{gathered}
b_1=\f{2d_0}{m^2d_1^2}\f{4d_0^2m^2B^2+d_1^2(1-m^2B^2)^2}{d_0^2-d_1^2},
\q\q
c_2=2mB^2\f{\sqrt{d_0}}{d_1^2},\\
c_0=\f{\sqrt{d_0}}{m}\left(1-m^2B^2\left(1-\f{2d_0^2}{d_1^2}\right)\right),
\q\q
c_1=-\f{1}{m\sqrt{d_0}}\left(1-m^2B^2\left(1-\f{4d_0^2}{d_1^2}\right)\right).
\end{gathered}
\ee
We then perform a change of coordinates from $(u,r,x,y)$ to $(\hat{u},\hat{r},x,\hat{y})$ defined by
\be
u=\sqrt{d_0}\,\hat{u},
\q\q
r=\f{\hat{r}}{\sqrt{d_0}},
\q\q
y=\f{2\sqrt{2}}{a_1d_1\sqrt{b_1}}\hat{y}.
\ee
By taking the limit $d_1\to0$, we then obtain that the metric functions simplify to
\be
\Omega^2=\hat{r}^2+B^2(1-\chi x^2),
\q\quad
U=-\f{\chi}{2d_0}(B^2+\hat{r}^2),
\q\quad
X^2=\f{1}{2}(1-x^2)(1+m^2B^2x^2),
\ee
where we have introduced $\chi=1-2m\hat{r}-m^2B^2$. Finally, we perform the change of coordinates given by
\be
\hat{u}=t+\f{1}{d_0}\int\f{\de\hat{r}}{2U},
\q\q
\hat{r}=\f{1}{\tilde{r}}.
\ee
This puts the metric in the form
\be
\de s^2=\f{1}{\Omega^2}\left(-f\de t^2+f^{-1}\de\tilde{r}^2+\tilde{r}^2\left(\f{\de x^2}{P}+P\de\hat{y}^2\right)\right),
\ee
where
\be
\Omega^2=1+\tilde{r}B^2\big(\tilde{r}-(1-m^2B^2)\tilde{r}x^2+2mx^2\big),
\q\q
f=(1+B^2\tilde{r}^2)\left(1-m^2B^2-\f{2m}{\tilde{r}}\right),
\ee
and $P=2X^2$. This is the original form of the Schwarzschild--Bertotti--Robinson spacetime, which was first presented in \cite{Podolsky:2025tle}.

\subsubsection[Flat topology, the charged $AIII$-metric and another solution]{Flat topology, the charged $\boldsymbol{AIII}$-metric and another solution}
\label{sec: flat VdB-C}

We now discuss the VdBC solution with flat topology. As was already mentioned in section \ref{sec:special K negative}, the original VdBC solution is not adapted to obtaining a flat topology. This is because the functions $\zeta^2$ in \eqref{hj_neq_0_funcs} and \eqref{j_0_funcs} cannot be set to a constant in the original VdBC parametrization, and the flat topology can only be obtained in a singular limit. Instead of taking this singular limit, we can instead use the parametrization provided by equations \eqref{X_for_K=0} and \eqref{coefs_constr}. In order to obtain a flat topology, the function $X$ has to be constant. This is the case when $(f_1,f_2,g_1,g_2)$ are all vanishing. However, the corresponding limit is still not so straightforward, as one can directly see in \eqref{coefs_constr} that the coefficient $f_2$ is in the denominator. Generally speaking, one can try to find various ways to obtain a regular limit, but we are interested only in the two special limits which recover the particular cases discussed in section \ref{sec:special K negative}. More precisely, these are the charged $AIII$-metric and the other subset of flat VdBC solutions.

\subsubsection*{First limit, the charged $\boldsymbol{AIII}$-metric}

The first way to obtain VdBC with flat topology is to send $f_1\to0$ and $f_2\to0$ with the conditions
\be
\f{d_1}{f_2}\to\underline{d}_1=\text{constant},
\q\q
\f{c_0-c_2d_0^2}{f_2}\to\underline{c}_0=\text{constant}.
\ee
In this case, the metric functions become
\be
\begin{gathered}
X=\sqrt{\f{c_2f_0(c_2f_0\underline{d}_1^2-2\underline{c}_0)}{b_1}},
\q\q
Y=\f{\sqrt{2}}{a_1f_2\underline{d}_1\sqrt{c_2f_0(c_2f_0\underline{d}_1^2-2\underline{c}_0)}}+\mathcal{O}(1),\\
\Omega^2=\f{d_0}{4}(c_1+2c_2d_0+2r)^2,
\q\q
U=-\f{1}{16b_1}(c_1-6c_2d_0+2r)(c_1+2c_2d_0+2r)^3.
\end{gathered}
\ee
Because of the residual dependency on $f_2$ in $Y$, we also need to rescale the coordinate $y$ as $y\to f_2^{-1}y$ in order for the limit $f_2\to0$ to be well-defined at the level of the metric. At the end of the day, following the construction of section \ref{sec:special K negative}, it can be shown that this spacetime is the charged $AIII$-metric, but with the parameters given by
\be
q^2=\f{2}{b_1d_0},
\q\q
m=\f{4c_2\sqrt{d_0}}{b_1}.
\ee
One can see that this corresponds to \eqref{charged AIII Omega U} with $c_2\to2c_2$.

\subsubsection*{Second limit, a flat Van den Bergh--Carminati subset}

The second way to obtain VdBC with flat topology is to send $f_1\to0$ and $f_2\to0$ while simultaneously sending $c_2\to0$ with the scaling $c_2\sim f_2^\alpha$ and $\alpha>1/2$. The condition that $g_1=0$ in this limit imposes that $g_0$ has to be given by
\be
g_0=-\f{c_0^2}{b_1f_0d_1^2}.
\ee
In this case the functions $X$ and $Y$ are
\be
X=i\f{c_0}{d_1\sqrt{b_1}},
\q\q
Y=-i\f{\sqrt{2}}{a_1c_0},
\ee
while $\Omega$ and $U$ become
\be
\Omega^2=\f{1}{4}(c_1+2r)\big(2c_0+(c_1+2r)(d_0+d_1x)\big),
\q\q
U=-\f{(c_1+2r)^4}{16b_1}.
\ee
These expressions match exactly \eqref{negative K X Y} and \eqref{negative K Omega U} which we have obtained in the limit $c_2=0$ for the special case $K<0$.

\section{Time-dependent case}
\label{sec:time-dep case}

We now return to the time-dependent case and explain how to approach the resolution of the remaining equations \eqref{final constraints}. Although we are not able to find the general form of the solutions, it is possible to write the equations in compact form using the insights obtained in the static case. We then present two branches of particular type II solutions obtained with simplifying assumptions.

\subsection{General form of the equations}

In the time-dependent case, the field equation $(\text{E}_{12})$ is also linear in $\Omega_1$ and can be rewritten in terms of derivatives with respect to $\Omega_2$. Recalling that $\Omega_2'\neq0$, introducing
\be
\Upsilon=\f{1}{X^2\Omega_2'},
\q\q
\alpha_1=\f{\dot{A}_1}{A_1},
\q\q
\beta_1=\f{\dot{B}_1}{2B_1},
\q\q
\delta_1=\f{\dot{D}_1}{D_1},
\ee
and after dividing by factors which can never vanish, equation \eqref{E12 spin coeffs} becomes equivalent to
\be\label{E12 time-dep}
(\text{E}_{12})&\q\ \f{\de^3\Omega_1}{\de\Omega_2^3}-\f{\de}{\de\Omega_2}\Big(\Upsilon X^2(\partial_u+\alpha_1-\beta_1)(\Upsilon\Omega_2)\Big)-\Upsilon X^2(\partial_u-\alpha_1-\beta_1)\Upsilon=0,
\ee
where we are denoting $\de/\de\Omega_2=(\Omega_2')^{-1}\partial_x$. Consistently, we recover \eqref{E12 static} in the static case. With the time-dependency however, it is not possible to immediately solve for $\Omega_1$ in a simple form which does not involve integrals of the various free functions.

Inspired by the static analysis, and exploiting the gauge freedom present in $\Omega_2$, we can restrict ourselves to the case $\Omega_2(u,x)=D_0(u)+xD_1(u)$. In this case, \eqref{E12 time-dep} can be solved if we introduce a function $Z(u,x)$ defined by $X=(Z''')^{-1/2}$. In terms of this function $Z$, the solution is
\be
\begin{split}
\Omega_1(u,x)
&=C_0(u)+xC_1(u)+x^2C_2(u)+\Omega_2(\partial_u+\alpha_1-\beta_1)Z'\cr
&\pe+(\beta_1-3\alpha_1-\delta_1)D_1Z+(\dot{D}_0-\delta_1D_0)Z'-D_1\dot{Z}.
\end{split}
\ee
If we now denote $\bar{x}=\Omega_2/D_1$ and introduce the functions
\bsub
\be
\bar{x}F(u,x)&=D_1(\partial_u+3\alpha_1-\beta_1+\delta_1)Z-Z'(\partial_u+2\alpha_1)\Omega_2-C_0+C_1\f{D_0}{D_1}+C_2\!\left(\bar{x}^2-\f{D_0^2}{D_1^2}\right),\\
G(u,x)&=\bar{x}^2F',\\
H(u,x)&=\Omega_0'''+\left(\f{G^2-\Omega_1^2}{4\Omega_2}\right)'''-\f{1}{2\Omega_2}\left(GG'''+\f{3}{\bar{x}^2}(G-\bar{x}G')(G'-\bar{x}G'')\right),
\ee
\esub
the final equation of motion \eqref{E22 spin coeffs} becomes equivalent to
\be\label{final time-dependent E22}
(\text{E}_{22})&\q\ \left(X^2H-\dot{F}+\bar{x}F'\big(2\alpha_1+\partial_u\ln\Omega_2\big)+\f{1}{2}(\alpha_1+\beta_1+2\delta_1)F\right)'=0.
\ee
This is the equation which generalizes \eqref{E22 static and gauge Omega2} to the time-dependent case. While this equation cannot be solved in full generality, we can study it with simplifying assumptions.

\subsection{Particular type D solutions}
\label{sec:time-dependent type D}

The final form \eqref{final time-dependent E22} of the remaining equation $(\text{E}_{22})$ can be simplified drastically if we set $F=0$. This also simplifies the function $H$. One way to obtain a vanishing $F$ is to set $Z(u,x)=Z_0(x)$ so that $X$ does not depend on time, along with
\be
\!D_0(u)=\f{d_0}{A_1(u)^2},
\quad
D_1(u)=\f{d_1}{A_1(u)^2},
\quad
B_1(u)=b_1A_1(u)^2,
\quad
C_1(u)=\f{d_1}{d_0}C_0(u),
\quad
C_2(u)=0,
\ee
which then also implies that $Y$ does not depend on time by virtue of \eqref{pi and Y after E11}. With these simplifications we then obtain that 
\be
H=\Omega_0'''=\f{b_1d_1^2}{4}\left(\f{1}{(d_0+d_1x)Z_0'''}\right)''',
\ee
and \eqref{final time-dependent E22} reduces, after an angular integration, to
\be
(\text{E}_{22})&\q\q\f{1}{Z_0'''}\left(\f{1}{(d_0+d_1x)Z_0'''}\right)'''=K.
\ee
Here $K$ is a time-independent constant, and this equation is the analogue of the result \eqref{final Omega 0 EOM} obtained in the static case.

Solutions to this equation can be found in the case $K=0$, and after a first triple integration we obtain that $Z_0$ must satisfy
\be
Z_0'''=\f{1}{(d_0+d_1x)(k_0+k_1x+k_2x^2)},
\ee
with some new constants $(k_0,k_1,k_2)$. Interestingly, we do not need to solve this equation for $Z_0$. In fact, we can forget about this auxiliary variable altogether and go back to $X=(Z_0''')^{-1/2}$. If we now rewind the steps presented above, and go back to the initial set of free data presented in \eqref{final free functions}, we find that the particular family of time-dependent solutions studied here is obtained with the choice
\be\label{boxed 4}
\boxed{
\begin{gathered}
A_1(u),
\q
B_1(u)=b_1A_1(u)^2,
\q
\Omega_1(u,x)=\f{d_0+d_1x}{d_0}C_0(u),\\
\quad
\Omega_2(u,x)=\f{d_0+d_1x}{A_1(u)^2},
\q
X(x)=\sqrt{(d_0+d_1x)(k_0+k_1x+k_2x^2)}.
\quad
\end{gathered}
}
\ee
The free functions of $u$ in this solution are $A_1(u)$ and $C_0(u)$. Surprisingly, we then find after computing $\mathscr{D}$ that these solutions are all of type D. 

It is natural to wonder about the structure of solutions which have $F\neq0$ and $C_2\neq0$. This branch is difficult to investigate in general, but we can for example obtain another type D solution with the choice
\be
\begin{gathered}
Z(u,x)=Z_0(x),
\q
D_0(u)=\f{d_0}{A_1(u)^2},
\q
D_1(u)=\f{d_1}{A_1(u)^2},
\q
B_1=b_1A_1(u)^2,\\
C_0(u)=\f{c_0}{A_1(u)},
\q\q
C_1=c_1C_0(u),
\q\q
C_2=c_2C_0(u).
\end{gathered}
\ee
In this case the function $F$ is non-vanishing and given by
\be
F(u,x)=\f{c_0\big(c_1d_0-d_1+2c_2d_0x+c_2d_1x^2\big)}{(d_0+d_1x)A_1(u)},
\ee
while $H$ remains equal to $H=\Omega_0'''$. The remaining equation $(\text{E}_{22})$ reduces after an angular integration to $X^2\Omega_0'''=K$. This is the equation already studied in section \ref{sec:static case}, and which we cannot solve for generic $K$ in terms of elementary functions. The case $K=0$ is analogous to the one studied in section \ref{sec:static type D}. In particular, the resulting solution is also of algebraic type D. Moreover, in the frame adapted to the PNDs of the Weyl tensor, we find that $\kappa=\sigma=\lambda=\nu=0$ and $\pi+\bar{\tau}=0$. There are precisely the conditions used in \cite{VandenBergh:2018fuf}, although the solutions found there are static. This means that our solution has to be equivalent to \cite{VandenBergh:2018fuf} after a change of coordinates which reabsorbs the time-dependent function $A_1(u)$.

It is tempting to interpret these result in light of what we have obtained in section \ref{sec:static type D} for the static case, where the case $K=0$ has also selected the subset of type D solutions. Unfortunately, we could not find a resolution of the above equations in the time-dependent case when $K\neq0$. Instead, in order to find type II solutions, we can undo the assumptions made above in this section and find another set of simplifications.

\subsection{Particular type II solutions}
\label{sec:time-dependent type II}

We now present another set of simplifying assumptions for the remaining equations \eqref{final constraints}, which enables to reach time-dependent type II solutions. Since we have to impose $\Omega_2'\neq0$, a simple assumption is to choose $\Omega_2(u,x)=xD_1(u)$. The $3^\text{rd}$ order angular derivatives in $(\text{E}_{12})$ can then be removed by choosing $\Omega_1(u,x)=C_0(u)+xC_1(u)+x^2C_2(u)$. Then, a natural assumption is to require that both $X$ and $Y$ be time-independent. This is done by setting $X(u,x)=X_0(x)$ and $B_1(u)=b_1A_1(u)^{-2}D_1(u)^{-2}$, where the last condition follows from the fact that $Y$ is given by \eqref{pi and Y after E11}. With these assumptions, and after dividing by an $r$-dependent term which can never vanish without making the whole solution singular, $(\text{E}_{12})$ becomes equivalent to
\be\label{rest of E12}
(\text{E}_{12})&\q\q\underbrace{\big(2D_1\dot{A}_1+\dot{D}_1A_1\big)}_{\text{branch 1}}\underbrace{\big(2xX_0'-X_0\big)}_{\text{branch 2}}=0.
\ee
We can now distinguish two branches of solutions, depending on which of the two factors in this expression is set to zero.

\subsubsection*{Branch 1a}

In the first branch we solve \eqref{rest of E12} by setting $D_1(u)=d_1A_1(u)^{-2}$. In order to solve the final equation, namely $(\text{E}_{22})$, we can then consider the simplest possibility and set $X_0(x)=x_0$ constant. With this, all of the angular dependency of the free functions is specified, and up to an $r$-dependent term which can never vanish without making the whole solution singular, $(\text{E}_{22})$ becomes equivalent to the vanishing of a polynomial in $x$. A unique solution to $(\text{E}_{22})$ is then obtained by setting $C_0(u)=c_0A_1(u)^{-1}$, $C_2(u)=c_2A_1(u)^{-1}$, and $b_1=-c_0^2x_0^{-2}$. At the end of the day, the free data \eqref{final free functions} for this solution is
\be\label{boxed 5}
\boxed{
\begin{gathered}
\quad
A_1(u),
\q\quad
B_1(u)=-\f{c_0^2}{x_0^2d_1^2}A_1(u)^2,
\q\quad
\Omega_1(u,x)=\f{c_0}{A_1(u)}+xC_1(u)+\f{c_2x^2}{A_1(u)},
\quad\\
\Omega_2(u,x)=\f{d_1x}{A_1(u)^2},
\q\quad
X(u,x)=x_0.
\end{gathered}
}
\ee
The free functions of $u$ in this solution are $A_1(u)$ and $C_1(u)$. The resulting exact solution is type II when $c_2\neq0$, and type D when $c_2=0$.

\subsubsection*{Branch 1b}

Staying within the first branch where we set $D_1(u)=d_1A_1(u)^{-2}$ to solve \eqref{rest of E12}, we can then solve $(\text{E}_{22})$ by setting $X_0(x)=x_0\sqrt{x}$, $C_0(u)=0$, and $C_2(u)=0$. The resulting solution is then of type D. If instead we choose
\be
C_2(u)=A_1(u)^{-1}\left(c_2-\f{3x_0^2}{2d_1}\int^uA_1(s)\de s\right)^{-1},~~~C_0(u)=0.
\ee
we get a type II solution. At the end of the day, the free data \eqref{final free functions} for this solution is
\be\label{boxed 6}
\boxed{
\begin{gathered}
\quad
A_1(u),
\q
B_1(u)=\f{b_1}{d_1^2}A_1(u)^2,
\q
\Omega_1(u,x)=xC_1(u)+x^2C_2(u),
\quad\\
\Omega_2(u,x)=\f{d_1x}{A_1(u)^2},
\q
X(u,x)=x_0\sqrt{x},
\end{gathered}
}
\ee
and this always describes a type II spacetime. The free functions of $u$ in this solution are $A_1(u)$ and $C_1(u)$.

\subsubsection*{Branch 2a}

In the second branch we solve \eqref{rest of E12} by setting $X_0(x)=x_0\sqrt{x}$. With this, all of the angular dependency of the free functions is specified, and up to an $r$-dependent term which can never vanish without making the whole solution singular, $(\text{E}_{22})$ becomes equivalent to the vanishing of a polynomial in $x$. The vanishing of the term of order $x^0$ requires to set $C_0(u)=0$, and $(\text{E}_{22})$ then reduces to a single term in $x^4$ proportional to
\be\label{E22 branch 2}
2D_1\Big(2D_1\ddot{A}_1+3\dot{D}_1\dot{A}_1+A_1\ddot{D}_1-4x_0^2\dot{A}_1C_2-x_0^2A_1\dot{C}_2\Big)+3x_0^2A_1C_2\big(x_0^2C_2-\dot{D}_1\big)=0.
\ee
Recalling that neither $x_0$, nor $D_1$, nor $A_1$ may vanish, this equation has more than one non-trivial solution. For example we may choose $C_2(u)=0$, $A_1(u)=a_1$, and $D_1(u)=d_0+d_1u$. At the end of the day, the free data \eqref{final free functions} for this solution is
\be\label{boxed 7}
\boxed{
\begin{gathered}
\quad
A_1(u)=a_1,
\q
B_1(u)=\f{b_1}{a_1^2(d_0+d_1u)^2},
\q
\Omega_1(u,x)=xC_1(u),
\quad\\
\Omega_2(u,x)=x(d_0+d_1u),
\q
X(u,x)=x_0\sqrt{x}.
\end{gathered}
}
\ee
This leads to a type II solution when $d_1\neq0$, and to a type D solution when $d_1=0$. The free function of $u$ in this solution is $C_1(u)$.

\subsubsection*{Branch 2b}

Among the alternative ways of solving \eqref{E22 branch 2}, we can also choose $C_2(u)=\dot{D}_1/x_0^2$ and $D_1(u)=d_1\dot{A}_1^2$. At the end of the day, the free data \eqref{final free functions} for this solution is
\be\label{boxed 8}
\boxed{
\begin{gathered}
\quad
A_1(u),
\q
B_1(u)=\f{b_1}{d_1^2A_1^2\dot{A}_1^4},
\q
\Omega_1(u,x)=xC_1(u)+\f{2d_1}{x_0^2}\dot{A}_1\ddot{A}_1x^2,
\quad\\
\Omega_2(u,x)=d_1x\dot{A}_1^2,
\q
X(u,x)=x_0\sqrt{x}.
\end{gathered}
}
\ee
This always leads to a type II solution, and the free functions of $u$ are $A_1(u)$ and $C_1(u)$. For lack of a better understanding of the systematic way to solve the remaining two equations in the time-dependent case, we do not speculate on the physical interpretation or the various limiting cases for the solutions which we have exhibited in this section, and keep this for future work.

\section{Conclusions and perspectives}
\label{sec:conclusion}

In this work we have introduced and analyzed in a systematic manner a new class of type II spacetimes with non-aligned and non-null Maxwell field. These solutions are axisymmetric with Killing vector $\partial_y$, and also admit a static subsector with Killing vector $\partial_u$. In order to derive this class of solutions, we have used the conformal-to-Kundt ansatz \eqref{metric} with $p=0$ and assumed that the electromagnetic field is purely magnetic as in \eqref{A_def}. The use of a conformal factor was inspired by the recent work \cite{Ovcharenko:2025cpm}, where its role in incorporating non-aligned electromagnetic fields was illustrated for type D spacetimes. Surprisingly, with our conformal-to-Kundt type II ansatz and the subsequent assumptions, the Einstein--Maxwell and Maxwell field equations simplify significantly and reduce, at the end of the day, to two constraint equations \eqref{final constraints} involving the data \eqref{final free functions}. The dependency of the metric in $x$ is controlled by $\Omega_1$ and $X$, while that contained in $\Omega_2$ is related to gauge freedom. The function $\Omega_1$ is the term linear in $r$ in the conformal factor, while $X$ controls the topology of the angular part of the spacetime.

In the static case, treated in section \ref{sec:static case}, we were able to solve the equation for $\Omega_1$ explicitly, but the resulting equation for $X$ is non-linear and does not have a solution in terms of elementary functions. Nevertheless, we were able to find a general analytical solution in the form of an infinite series in section \ref{sec:static type II}. The resulting solution contains several special cases in which the series truncates to a finite number of terms. The first case is considered in section \ref{sec:special K negative}, and corresponds to a type II solution with flat topology. The second case, considered in section \ref{sec:special K positive}, is also of algebraic type II and corresponds to the topology of the $\alpha$-Grushin plane with $\alpha=2$. The last case, studied in section \ref{sec:static type D}, corresponds to type D spacetimes, and we found a one-to-one map between this case and the solutions by Van den Bergh and Carminati \cite{VandenBergh:2018fuf}. Therefore, we can interpret our general class of static solutions as a type II generalization of the Van den Bergh--Carminati spacetimes, with in addition also a richer structure of horizon topologies. All these static solutions and their relationships are represented in the scheme \ref{main scheme}.

In the time-dependent case, studied in section \ref{sec:time-dep case}, we could not find the general solution to the remaining field equations \eqref{final constraints}, and we were only able to consider some special cases. Interestingly, although some of these solutions contain non-trivial $u$-dependent free functions, they are of type D and have all the properties used by Van den Bergh and Caminati to derive their static solutions. This suggests that these time-dependent type D solutions could actually belong to the VdBC class, although we could not find an explicit transformation to prove this. We were also able to exhibit some new time-dependent type II solutions, however only for some special forms of the function $X$, namely $X=x_0$ constant or $X=x_0\sqrt{x}$. In spite of this, we can still attempt at providing a physical interpretation in the general case. It was shown in \cite{Ovcharenko:2025cpm,Podolsky:2025tle,Ovcharenko:2026byw} that the non-aligned Maxwell field is actually related to the external Bertotti--Robinson field in which the spacetime is immersed. With this in mind, we can interpret our time-dependent type II solutions as spacetimes immersed in an external \textit{time-dependent} uniform electromagnetic field.

There are many interesting perspectives for future work. In particular, we plan to investigate in more detail the time-dependent case and to find a sharper physical interpretation as well as possible non-trivial physical applications. Since the Griffiths solutions can be interpreted in terms of colliding gravitational and electromagnetic waves \cite{Griffiths:1986vh,griffiths_1975_zjpfs-fep09}, a natural question is whether this interpretation can be extended to the present solutions as well. It would also be interesting to go back to our initial assumptions about the structure of the solutions, and to extend the construction to conformal-to-Robinson--Trautman spacetimes obtained with $p=1$ in \eqref{metric}. More generally, an important prospect is to find uniqueness or extension results for all the assumptions which we have made in the construction, such as the choice $p=0$, the choice $\mathcal{F}=\text{id}$ in \eqref{A general solution}, or the magnetic ansatz \eqref{A_def} for the gauge field. We have also left aside the discussion of the relationship and the limits to the Einstein--Maxwell spacetimes studied by Cahen, Griffiths, Leroy, Spelkens, and Szekeres \cite{szekeres1966propagation,cahen1966exact,cahen1967espaces,griffiths_1975_zjpfs-fep09,leroy1979robinson,Griffiths:1986vh}.

\section*{Acknowledgements}

We warmly thank Ji\v{r}\'{i} Podolsk\'{y} for feedback on the manuscript. The work of MG is partly supported by the ANR PRC project “GeneraSyOn” (\href{https://doi.org/10.67599/ANR-25-CE57-6085}{ANR-25-CE57-6085}). HO is supported by the Czech Science Foundation Grant No. GA\v{C}R 26-22381S, and by the Charles University Grant No. GAUK 260325.

\newpage

\appendix

\section{Supplementary material}
\label{app:mathematica}

Here we explain the structure of the Wolfram Mathematica file attached to this work. This file is entirely standalone and does not require any external packages. It contains the following sections:

\paragraph{\texttt{\textcolor{brown}{Initialization}}}
~\\
This section must always be evaluated entirely. It contains the following subsections:
\begin{itemize}
\item[] \textbf{\texttt{\textcolor{brown}{Definitions}}}\\
This contains three short convenient definitions of derivatives operators.
\item[] \textbf{\texttt{\textcolor{brown}{Tetrad and metric}}}\\
This contains the definition of the tetrad \eqref{type II seed}, the metric, and its Christoffel coefficients. The Lorentz transformations \eqref{type I and III parameters} are denoted \textbf{\texttt{\textcolor{brown}{L1}}} and \textbf{\texttt{\textcolor{brown}{L3}}}, and can be turned on/off with parameters \textbf{\texttt{\textcolor{brown}{T1}}} and \textbf{\texttt{\textcolor{brown}{T3}}} which are set to 1/0 in the rest of the code depending on the context.
\item[] \textbf{\texttt{\textcolor{brown}{Weyl scalars}}}\\
This computes the Riemann, Ricci, and Weyl tensors, the Weyl scalars, the type D invariant $\mathscr{D}$ called \textbf{\texttt{\textcolor{brown}{typeD}}}, and the speciality index to verify that the initial tetrad is algebraically special.
\item[] \textbf{\texttt{\textcolor{brown}{Spin and Ricci coefficients}}}\\
This computes all the Newman--Penrose spin coefficients and the Ricci coefficients $\Phi_{ij}$.
\item[] \textbf{\texttt{\textcolor{brown}{Defining the field equations}}}\\
This computes the field strength corresponding to \eqref{A_def}, the Faraday scalars $\Phi_i$, the field equations \eqref{full equations}, and shows that only one Maxwell equation is non-trivial, as claimed in \eqref{A_def}.
\end{itemize}

\paragraph{\texttt{\textcolor{brown}{Vacuum Robinson--Trautman}}}
~\\
This reproduces the results for vacuum Robinson--Trautman presented in section \ref{sec:Kundt and RT}.

\paragraph{\texttt{\textcolor{brown}{Vacuum Kundt}}}
~\\
This reproduces the results for vacuum Kundt presented in section \ref{sec:Kundt and RT}.

\paragraph{\texttt{\textcolor{brown}{Non-aligned static case}}}
~\\
This follows the structure of section \ref{sec:solving} in the static case. One of the cells needs to simplify the invariant \textbf{\texttt{\textcolor{brown}{typeD}}} and the equations \textbf{\texttt{\textcolor{brown}{EM12}}} and \textbf{\texttt{\textcolor{brown}{EM22}}}, which takes about 4 minutes on a 2020 MacBook Pro. Then, there are two subsections which verify the type II solutions of section \ref{sec:static type II}, and a subsection which shows that the case $K=0$ is type D and equivalent to Van den Bergh--Carminati.

\paragraph{\texttt{\textcolor{brown}{Non-aligned time-dependent case}}}
~\\
This follows the structure of section \ref{sec:solving} in the time-dependent case. One of the cells needs to simplify the invariant \textbf{\texttt{\textcolor{brown}{typeD}}} and the equations \textbf{\texttt{\textcolor{brown}{EM12}}} and \textbf{\texttt{\textcolor{brown}{EM22}}}, which takes about 15 minutes on a 2020 MacBook Pro. Then, there are five subsections which verify the type D and type II solutions presented in section \ref{sec:time-dep case}.

\section{Van den Bergh--Carminati with hyperbolic topology}
\label{sec:hyperbolic VdBC}

In this appendix we investigate the Van den Bergh--Carminati solutions with hyperbolic topology. Although these hyperbolic VdBC solutions do not appear as a limiting case of our solutions, we include them here for completeness and in order to be consistent with all the subcases treated in the main text and depicted on the scheme \ref{main scheme}. We do not investigate these solutions in great detail, but we want to show how the charged $AII$-metric can be obtained as a limiting case.

In section \ref{sec:static type D}, we showed that the Van den Bergh--Carminati solution is diffeomorphic to our solution with $X$ given by \eqref{X_for_K=0} and with $g_1$ and $g_2$ satisfying \eqref{coefs_constr}. Hyperbolic topology can be obtained if we use the coordinate freedom to set
\be\label{hyperbolic_gauge_choice}
f_0=-\f{1}{2g_0},
\q\q
f_1=0,
\q\q
f_2=-f_0.
\ee
With this, the first factor in \eqref{X_for_K=0} becomes proportional to $x^2-1$. Note that in the case of spherical topology we have used above \eqref{spherical VdBC intermediary} the choice $f_0=+1/(2g_0)$, $f_1=0$, $f_2=-f_0$, which makes the first factor in \eqref{X_for_K=0} proportional to $1-x^2$ instead. The solution with hyperbolic topology can be obtained if we choose
\be
b_1=2\left(c_2^2d_0^2-\f{c_0^2}{d_0^2-d_1^2}\right),
\ee
and then take the limit $d_1\to0$. The reason for such a specific choice for $b_1$ is that in this case the coefficient $g_1$ in \eqref{coefs_constr} becomes zero, and the $d_1\to0$ limit gives $g_2=0$. With these choices we finally obtain when $d_1\to0$ that
\be
X^2=\f{1}{2}(x^2-1),
\q\q
Y^2=\f{4}{a_1^2b_1d_1^2(x^2-1)}+\mathcal{O}(1).
\ee
By performing the transformation
\be
x=\cosh\psi,
\q\q
y=\f{2\sqrt{2}}{a_1d_1\sqrt{b_1}}\varphi,
\ee
the limit $d_1\to0$ becomes well-defined at the level of the metric and the $(xy)$ sector becomes
\be
\f{\de x^2}{2X^2}+\f{\de y^2}{2Y^2}=\de\psi^2+\sinh^2\psi\,\de\varphi^2.
\ee
If we now change the coordinates as
\be
u=\sqrt{d_0}\,t+\int\f{\de r}{2U},
\q\q
r=\f{1}{\tilde{r}\sqrt{d_0}}-\f{c_1+c_2d_0}{2}-\f{c_0}{2d_0},
\ee
the metric becomes
\be
\de s^2=-f\de t^2+f^{-1}\de\tilde{r}^2+\tilde{r}^2\big(\de\psi^2+\sinh^2\psi\de\varphi^2\big),
\ee
with 
\be
f=-1+\f{2\sqrt{d_0}}{c_0-c_2d_0^2}\f{1}{\tilde{r}}+\f{d_0}{c_2^2d_0^4-c_0^2}\f{1}{\tilde{r}^2}.
\ee
If we now reparametrize the constants as
\be
d_0=\f{4c_0^2m^2q^4}{(m^2-q^2)^2},
\q\q
c_2=\f{(m^2-q^2)^3(m^2+q^2)}{16c_0^3m^4q^8},
\ee
we get
\be
f=-1-\f{2m}{\tilde{r}}+\f{q^2}{\tilde{r}^2},
\ee
which corresponds precisely to the charged $AII$-metric. This proves that the hyperbolic Van den Bergh--Carminati solutions contain as a subcase the charged $AII$-metric, as stated on the summary scheme \ref{main scheme}.

\bibliography{Biblio.bib}

\providecommand{\href}[2]{#2}\begingroup\raggedright\begin{thebibliography}{10}

\bibitem{VandenBergh:2016ooq}
N.~Van~den Bergh, ``{Algebraically special Einstein{\textendash}Maxwell
  fields}'', \href{http://dx.doi.org/10.1007/s10714-016-2171-x}{\emph{Gen. Rel.
  Grav.} {\bfseries 49} (2017) 9},
  [\href{https://arxiv.org/abs/1605.05830}{{\ttfamily 1605.05830}}].

\bibitem{VandenBergh:2018fuf}
N.~Van~den Bergh, ``{A new class of non-aligned Einstein{\textendash}Maxwell
  solutions with a geodesic, shearfree and non-expanding multiple
  Debever{\textendash}Penrose vector}'',
  \href{http://dx.doi.org/10.1088/1361-6382/aaebad}{\emph{Class. Quant. Grav.}
  {\bfseries 35} (2018) 245004},
  [\href{https://arxiv.org/abs/1806.09950}{{\ttfamily 1806.09950}}].

\bibitem{Griffiths:1986vh}
J.~B. Griffiths, ``{Algebraically special, nonaligned, non-null
  Einstein-Maxwell fields}'',
  \href{http://dx.doi.org/10.1007/BF00770716}{\emph{General Relativity and
  Gravitation} {\bfseries 18} (1986) 389--393}.

\bibitem{VandenBergh:2020lvf}
N.~Van~den Bergh and J.~Carminati, ``{Non-aligned Einstein{\textendash}Maxwell
  Robinson{\textendash}Trautman fields of Petrov type D}'',
  \href{http://dx.doi.org/10.1088/1361-6382/abbba3}{\emph{Class. Quant. Grav.}
  {\bfseries 37} (2020) 215010},
  [\href{https://arxiv.org/abs/2009.11516}{{\ttfamily 2009.11516}}].

\bibitem{Stephani:2003tm}
H.~Stephani, D.~Kramer, M.~A.~H. MacCallum, C.~Hoenselaers and E.~Herlt,
  \emph{{Exact solutions of Einstein's field equations}}.
\newblock Cambridge Monographs on Mathematical Physics. Cambridge Univ. Press,
  Cambridge, 2003,
  \href{http://dx.doi.org/10.1017/CBO9780511535185}{10.1017/CBO9780511535185}.

\bibitem{Debever:1983pi}
R.~Debever, N.~Kamran and R.~g. Mclenaghan, ``{A single expression for the
  general solution of Einstein's vacuum and electrovac field equations with
  cosmological constant for Petrov type D admitting a non-singular aligned
  Maxwell field}'',
  \href{http://dx.doi.org/10.1016/0375-9601(83)90469-3}{\emph{Phys. Lett. A}
  {\bfseries 93} (1983) 399--402}.

\bibitem{Debever:1984yxe}
R.~Debever, N.~Kamran and R.~G. McLenaghan, ``{Exhaustive integration and a
  single expression for the general solution of the type D vacuum and
  electrovac field equations with cosmological constant for a nonsingular
  aligned Maxwell field}'', \href{http://dx.doi.org/10.1063/1.526386}{\emph{J.
  Math. Phys.} {\bfseries 25} (1984) 1955--1972}.

\bibitem{Plebanski:1976gy}
{Pleba\'nski, J. F. and Demia\'nski, M.}, ``{Rotating, charged, and uniformly
  accelerating mass in general relativity}'',
  \href{http://dx.doi.org/10.1016/0003-4916(76)90240-2}{\emph{Annals Phys.}
  {\bfseries 98} (1976) 98--127}.

\bibitem{Ovcharenko:2025cpm}
H.~Ovcharenko and J.~Podolsk{\'y}, ``{New class of rotating charged black holes
  with nonaligned electromagnetic field}'',
  \href{http://dx.doi.org/10.1103/8wkz-th6v}{\emph{Phys. Rev. D} {\bfseries
  112} (2025) 064076}, [\href{https://arxiv.org/abs/2508.04850}{{\ttfamily
  2508.04850}}].

\bibitem{Furugori:2026qbb}
H.~Furugori and S.~Tomizawa, ``{Generalized Black Holes with Fully Non-aligned
  Electromagnetic Fields}'',
  [\href{https://arxiv.org/abs/2609.10332}{{\ttfamily 2609.10332}}].

\bibitem{griffiths_1975_zjpfs-fep09}
J.~Griffiths, ``Colliding gravitational and electromagnetic waves'',
  \href{http://dx.doi.org/10.1016/0375-9601(75)90254-6}{\emph{Physics Letters
  A} {\bfseries 54} (Oct., 1975) }.

\bibitem{cahen1967espaces}
M.~Cahen and J.~Spelkens, ``{Espaces de type III solutions des {\'e}quations de
  Maxwell-Einstein}'', {\emph{Bulletins de l'Acad{\'e}mie Royale de Belgique}
  {\bfseries 53} (1967) 817--826}.

\bibitem{cahen1966exact}
M.~Cahen and J.~Leroy, ``{Exact solutions of Einstein-Maxwell equations}'',
  {\emph{Journal of Mathematics and Mechanics} {\bfseries 16} (1966) 501--508}.

\bibitem{szekeres1966propagation}
P.~Szekeres, ``On the propagation of gravitational fields in matter'',
  {\emph{Journal of Mathematical Physics} {\bfseries 7} (1966) 751--761}.

\bibitem{Ovcharenko:2026byw}
H.~Ovcharenko and J.~Podolsk{\'y}, ``{Static black holes in an external uniform
  electromagnetic field: Reissner-Nordstr{\"o}m black holes accelerating in
  Bertotti-Robinson spacetime}'',
  \href{http://dx.doi.org/10.1103/824d-8zbj}{\emph{Phys. Rev. D} {\bfseries
  114} (2026) 024068}, [\href{https://arxiv.org/abs/2602.15462}{{\ttfamily
  2602.15462}}].

\bibitem{Plebanski:1975xfb}
J.~F. Pleba{\~n}ski, ``{A class of solutions of Einstein-Maxwell equations}'',
  \href{http://dx.doi.org/10.1016/0003-4916(75)90145-1}{\emph{Annals Phys.}
  {\bfseries 90} (1975) 196--255}.

\bibitem{Carter:1968ks}
B.~Carter, ``{Hamilton-Jacobi and Schrodinger separable solutions of Einstein's
  equations}'', \href{http://dx.doi.org/10.1007/BF03399503}{\emph{Commun. Math.
  Phys.} {\bfseries 10} (1968) 280--310}.

\bibitem{Gray:2025lwy}
F.~Gray, D.~Kubiz\v{n}\'{a}k, H.~Ovcharenko and J.~Podolsk{\'y}, ``{Hidden
  symmetries and separability structures of Ovcharenko-Podolsk{\'y} and
  conformal-to-Carter spacetimes}'',
  \href{http://dx.doi.org/10.1103/8832-htpg}{\emph{Phys. Rev. D} {\bfseries
  113} (2026) 044050}, [\href{https://arxiv.org/abs/2511.21538}{{\ttfamily
  2511.21538}}].

\bibitem{Kubiznak:2007kh}
D.~Kubiz\v{n}\'{a}k and P.~Krtou\v{s}, ``{On conformal Killing-Yano tensors for
  Plebanski-Demianski family of solutions}'',
  \href{http://dx.doi.org/10.1103/PhysRevD.76.084036}{\emph{Phys. Rev. D}
  {\bfseries 76} (2007) 084036},
  [\href{https://arxiv.org/abs/0707.0409}{{\ttfamily 0707.0409}}].

\bibitem{Podolsk2019}
J.~Podolsk\'{y} and R.~\v{S}varc, ``{Gyratons in the Robinson-Trautman and
  Kundt classes}'',
  \href{http://dx.doi.org/10.1103/physrevd.99.044004}{\emph{Physical Review D}
  {\bfseries 99} (Feb., 2019) }.

\bibitem{Griffiths:2009dfa}
J.~B. Griffiths and J.~Podolsk{\'y}, \emph{{Exact Space-Times in Einstein's
  General Relativity}}.
\newblock Cambridge Monographs on Mathematical Physics. Cambridge University
  Press, Cambridge, 2009,
  \href{http://dx.doi.org/10.1017/CBO9780511635397}{10.1017/CBO9780511635397}.

\bibitem{Podolsky:2019gro}
J.~Podolsk{\'y}, R.~{\v{S}}varc, V.~Pravda and A.~Pravdov\'{a}, ``{Black holes
  and other exact spherical solutions in Quadratic Gravity}'',
  \href{http://dx.doi.org/10.1103/PhysRevD.101.024027}{\emph{Phys. Rev. D}
  {\bfseries 101} (2020) 024027},
  [\href{https://arxiv.org/abs/1907.00046}{{\ttfamily 1907.00046}}].

\bibitem{Pravda:2016fue}
V.~Pravda, A.~Pravdov\'{a}, J.~Podolsk{\'y} and R.~\v{S}varc, ``{Exact
  solutions to quadratic gravity}'',
  \href{http://dx.doi.org/10.1103/PhysRevD.95.084025}{\emph{Phys. Rev. D}
  {\bfseries 95} (2017) 084025},
  [\href{https://arxiv.org/abs/1606.02646}{{\ttfamily 1606.02646}}].

\bibitem{Borza2022}
S.~Borza, ``{Distortion Coefficients of the $\alpha$-Grushin Plane}'',
  \href{http://dx.doi.org/10.1007/s12220-021-00736-8}{\emph{The Journal of
  Geometric Analysis} {\bfseries 32} (Jan., 2022) }.

\bibitem{Borza2025}
S.~Borza and K.~Tashiro, ``{Curvature‐dimension condition of sub‐Riemannian
  $\alpha$‐Grushin half‐spaces}'',
  \href{http://dx.doi.org/10.1112/tlm3.70017}{\emph{Transactions of the London
  Mathematical Society} {\bfseries 12} (2025) }.

\bibitem{Podolsky:2025tle}
J.~Podolsk{\'y} and H.~Ovcharenko, ``{Kerr Black Hole in a Uniform
  Bertotti-Robinson Magnetic Field: An Exact Solution}'',
  \href{http://dx.doi.org/10.1103/rfgv-ybz5}{\emph{Phys. Rev. Lett.} {\bfseries
  135} (2025) 181401}, [\href{https://arxiv.org/abs/2507.05199}{{\ttfamily
  2507.05199}}].

\bibitem{leroy1979robinson}
J.~Leroy, ``{On the Robinson, Schild, and Strauss solution of the
  Einstein-Maxwell equations}'', {\emph{General Relativity and Gravitation}
  {\bfseries 11} (1979) 245--251}.

\end{thebibliography}\endgroup
\bibliographystyle{Biblio}

\end{document}